\documentclass[aps,prl,twocolumn,superscriptaddress,amsmath,amssymb,floatfix]{revtex4-2}

\usepackage{float}
\usepackage[pdftex]{graphicx,xcolor}
\usepackage{dcolumn}
\usepackage{bm}
\usepackage{ascmac}
\usepackage{array}
\usepackage{siunitx}
\usepackage{physics}
\usepackage{color}
\usepackage{soul}
\usepackage{hyperref}
\hypersetup{
     colorlinks=true,
     citecolor=blue,
     linkcolor=blue,
     }
\begin{document}

\title {Topological charge of acoustic chiral phonons in structurally chiral media}

\author {Hidetoshi Wada}
\affiliation{
Department of Physics, Institute of Science Tokyo, 2-12-1 Ookayama, Meguro-ku, Tokyo 152-8551, Japan}

\author {Jun-ichiro Kishine}
\affiliation{
Division of Natural and Environmental Sciences, The Open University of Japan, Chiba 261-8586, Japan}

\affiliation{
Institute for Molecular Science, Okazaki, Aichi 444-8585, Japan}

\author {Haruki Watanabe}

\affiliation{
Department of Physics, Hong Kong University of Science and
Technology, Clear Water Bay, Hong Kong, China
}

\affiliation{
Institute for Advanced Study, Hong Kong University of Science and Technology, Clear Water Bay, Hong Kong, China
}

\affiliation{
Center for Theoretical Condensed Matter Physics, Hong Kong
University of Science and Technology, Clear Water Bay, Hong Kong, China
}

\author {Shuichi Murakami}
\affiliation{
Department of Physics, Institute of Science Tokyo, 2-12-1 Ookayama, Meguro-ku, Tokyo 152-8551, Japan}

\affiliation{
Department of Applied Physics, University of Tokyo, 7-3-1 Hongo, Bunkyo-ku, Tokyo 113-8656, Japan \\
}

\affiliation{
International Institute for Sustainability with Knotted Chiral Meta Matter (WPI-SKCM$^{2}$), Hiroshima University, Higashi-hiroshima, Hiroshima 739-0046, Japan}

\affiliation{
Center for Emergent Matter Science, RIKEN, Hirosawa, Wako, Saitama 351-0198, Japan}

\date{\today}

\begin{abstract}
Chirality is a key concept for novel phenomena originating from symmetry lowering, and plays an important role not only in electronic systems but also in acoustic metamaterials. 
In this study, we propose a universal theory for acoustic phonons in chiral media. 
We show that the chirality splits the two transverse acoustic (TA) phonon modes at order $k^{2}$, and these modes have degeneracy at $\bm{k}=0$ characterized by a topological monopole charge $C=\pm2$ or $\pm10$ for the chiral cubic crystals.
The maximum value of $\abs{C}=10$ is far beyond the bound $|C|\le4$ for symmetry-protected Weyl points. 
In a spherically symmetric limit, the TA modes are helicity eigenstates having degeneracy at $\bm{k}=0$ with charge $\pm2$. 
Breaking time-reversal symmetry (TRS) splits the degeneracy at $\bm{k}=0$ into Weyl points at finite momenta due to this nontrivial topological charge. 
We confirm these results in a lattice model with space group (SG) No.~196 ($F23$).
\end{abstract}

\maketitle

% ------------------------------------------------------------
% Introduction
% ------------------------------------------------------------
Chirality, defined by the absence of improper rotational symmetries, plays a central role in spin textures~\cite{Muehlbauer2009ScienceSkyrmion,Nagaosa2013NatNanoSkyrmion,Togawa2012Chiral}, electronic states~\cite{Chang2018NatMatChiralCrystal,Sanchez2019NatureChiralFermion,Yan2024AnnRevElectronicChirality}, and phonons~\cite{Juraschek2025Chiral} in crystalline solids.
For phonons, chirality has mostly been discussed in terms of vibrations carrying angular momentum~\cite{Zhang2014PRLPhononAngularMomentum,Zhang2015PRLChiralPhonon,Zhu2018NatCommWSe2}, whereas the influence of the geometric chirality of crystal structures remains less understood~\cite{Ishito2023NatPhysHgS,Ueda2023Chiral,Oishi2024Selective,Sun2026Momentum}. 
Geometric chirality splits the two transverse acoustic (TA) modes, known as acoustical activity~\cite{Portigal1968,PhysRevB.2.2049,PhysRevB.4.356}. 
Since these TA modes are in the long-wavelength limit, we can expect that their behavior should be described by coarse-graining the system, where microscopic structures are smeared out, and the theory should be described universally in terms of only a few parameters. 

In this Letter, we develop a long-wavelength theory for acoustic waves in a chiral medium with spatial periodicity. 
This theory also describes acoustic phonons in chiral cubic crystals. 
By using a continuum theory based on micropolar elasticity~\cite{Eringen1999Microcontinuum,Nowacki1986Theory,PhysRevLett.125.245302,matsuo2026generalizedcontinuumtheoryphonon}, we derive a universal form of the dynamical matrix for acoustic waves in a chiral crystal, and show that the TA waves always have topological nature, by the monopole charge $C$ of the TA phonon bands at the $\Gamma$ point, and it is either $C=\pm2$ or $\pm10$ depending on the $\bm{k}$-dependent chirality for the chiral cubic crystals. 
This maximum value $C=\pm10$ is far beyond the bound $|C|\le4$ for symmetry-protected Weyl points in crystals~\cite{Zhang2020PRBQuadrupleWeyl,Cui2021PRBChargeFour,Yu2022SciBullEncyclopedia,Chen2022NCMaxWeyl}. 
In the spherically symmetric limit, the TA modes become helicity eigenstates with helicity $\lambda=\pm1$ and carry the charge $C=-2\lambda$. 
The large value of the charge $\pm10$ results from the crystallographic symmetry combined with the degeneracy of Goldstone modes. 
This value of the charge becomes manifest when we break time-reversal symmetry (TRS), e.g., by rotating the medium or applying a magnetic field: this opens a gap between the TA modes at the $\Gamma$ point and splits the charge into Weyl points with unit charges. 
We note that our theory describes phonons in materials and acoustic waves in acoustic metamaterials under the chiral cubic symmetry $T$ or $O$. 
We confirm these results in a lattice model with space group (SG) No.~196 ($F23$).

\begin{figure*}[t]
    \centering
    \includegraphics[scale=0.6]{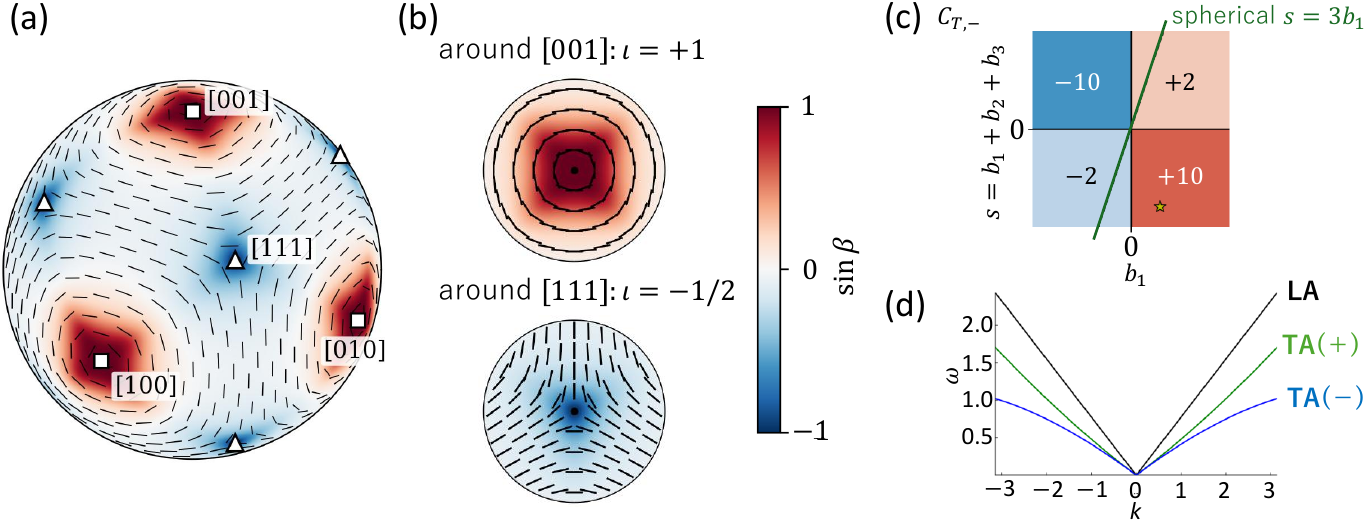}
    \caption{Monopole charges of the acoustic modes. (a) $\sin\beta$ (color) and the winding $\iota$ (segments) for the lower TA mode on the sphere $|\bm{k}|=3$, with the parameters marked by the star in (c). The squares and triangles denote the $\langle100\rangle$ and $\langle111\rangle$ axes. (b) Close-ups around [001] and [111], where $\bm{u}_{1}$ winds by $\iota=+1$ and $-1/2$, respectively. (c) Phase diagram of $C_{T,-}$ in the $(b_{1},s)$ plane from Eq.~(\ref{eq: C}). The green line represents the spherically symmetric line. (d) Dispersion of the acoustic modes in the spherically symmetric system for $a_{1}=0.6$, $a_{2}=0.2$, and $b=0.03$. }
    \label{fig: T}
\end{figure*}

% ------------------------------------------------------------
\textit{Effective dynamical matrix of a chiral continuum.}---
In the long-wavelength limit, we can coarse-grain the system, and expect that the acoustic waves are described by the elasticity theory of a continuum medium. 
In classical linear elasticity, the potential energy density is $V=\frac{1}{2}E_{ijkl}e_{ij}e_{kl}$, where $E_{ijkl}$ is the fourth-rank elastic stiffness tensor, and $e_{ij}=(\partial_{i}u_{j}+\partial_{j}u_{i})/2$ is the strain of the displacement field $\bm{u}(\bm{r},t)$. 
The resulting dynamical matrix $(D_{\mathrm{c}})_{jl}=E_{ijkl}k_{i}k_{k}$ is invariant under spatial inversion ($\bm{k}\rightarrow-\bm{k}$), even in a chiral medium. 
Classical elasticity therefore does not include chirality, leading to no chirality-induced splitting of the TA modes. 

To incorporate chirality, we need to retain some information on the microscopic chiral structure. 
For this purpose, we use the micropolar continuum
theory~\cite{Eringen1999Microcontinuum,Nowacki1986Theory}, in which a microrotation field $\bm{\varphi}(\bm{r},t)$ is introduced in addition to $\bm{u}(\bm{r},t)$ (see Supplemental Material~\cite{SM}). 
In this case, the microdeformations of the elements in the continuum can be determined by two linear micropolar strain tensors $\varepsilon_{kl}=\partial_{k}u_{l}-\epsilon_{klm}\varphi_{m}$ and $\gamma_{kl}=\partial_{k}\varphi_{l}$. 
Here $\epsilon_{klm}$ is the Levi-Civita symbol, and the Einstein summation convention is used. 
The strain energy density is given by the quadratic form $U = \frac{1}{2}A_{klmn}\varepsilon_{kl}\varepsilon_{mn} + \frac{1}{2}B_{klmn}\gamma_{kl}\gamma_{mn} + C_{klmn}\varepsilon_{kl}\gamma_{mn}$, where the last term, which is odd under the inversion operation, is the chiral term that splits the TA modes, while the other terms do not. 

With this energy density $U$, we derive the low-energy effective theory from the Lagrangian density $\mathcal{L} = \frac{1}{2}\rho\bm{\dot{u}}^{2} + \frac{1}{2}\rho j \bm{\dot{\varphi}}^{2} - U$, where $\rho$ and $j$ represent the mass density and microinertia, respectively (see Supplemental Material~\cite{SM} for details). 
Since $\bm{\varphi}$ is gapped, its inertia is negligible in the low-energy limit.
For the plane-wave form $(\bm{u},\bm{\varphi})=(\bm{U},\bm{\Phi})e^{i(\bm{k}\cdot\bm{r}-\omega t)}$, the equations of motion reduce to $\rho\omega^{2}\bm{U}=D^{uu}\bm{U}+D^{u\varphi}\bm{\Phi}$ and $0=D^{u\varphi\dagger}\bm{U}+D^{\varphi\varphi}\bm{\Phi}$. 
By eliminating $\Phi_{s}$, we obtain the effective dynamical matrix as  $D(\bm{k})=D^{uu}-D^{u\varphi}\left(D^{\varphi\varphi}\right)^{-1}D^{u\varphi\dagger}$. 
For point group $T$, the effective dynamical matrix up to third order in $\bm{k}$ is
\begin{equation}
    \begin{aligned}[b]
        D_{T}(\bm{k})=&\,(a_{2}+a_{3})k^{2}+\eta\,\mathrm{diag}(k_{x}^{2},k_{y}^{2},k_{z}^{2})\\
        &-a_{3}(\bm{k}\cdot\bm{S})^{2}+\bm{h}(\bm{k})\cdot\bm{S},
    \end{aligned}
    \label{eq: DT}
\end{equation}
where $\eta=a_{1}-a_{2}-a_{3}$ and $h_{i}=(b_{1}k_{i}^{2}+b_{2}k_{i+1}^{2}+b_{3}k_{i+2}^{2})k_{i}$ with $(i,i+1,i+2)$ a cyclic permutation of $(x,y,z)$, and $(S_{i})_{jk}=-i\epsilon_{ijk}$ are the spin-1 matrices.
The real constants $a_{i}$ and $b_{i}$ are given in terms of $A_{klmn}$, $B_{klmn}$, $C_{klmn}$, and the details are provided in Supplemental Material~\cite{SM}.
Equation~(\ref{eq: DT}) describes the low-energy behavior of the two TA modes and the longitudinal acoustic (LA) mode. 
Among the terms on its right hand side, only the last term $\bm{h}(\bm{k})\cdot\bm{S}$, which originates from the chiral term in $U$, is odd in $k$, reflecting the fact that it comes from chirality. 

% ------------------------------------------------------------
\textit{Monopole charge for chiral cubic symmetry $T$.}---
To characterize the chirality-induced splitting of the TA modes, we project Eq.~(\ref{eq: DT}) onto the transverse plane with $P_{\mathrm{TA}}=1-\hat{\bm{k}}\hat{\bm{k}}^{T}$, up to a common shift $a_{2}k^{2}$: 
\begin{align}
    D_{\text{TA}}(\bm{k})=\eta k^{2}A_{\perp}+k^{3}f(\hat{\bm{k}})\,(\hat{\bm{k}}\cdot\bm{S}), \label{eq: DTA}
\end{align}
where $A_{\perp}=P_{\mathrm{TA}}\,\mathrm{diag}(\hat{k}_{x}^{2},\hat{k}_{y}^{2},\hat{k}_{z}^{2})\,P_{\mathrm{TA}}$ and $f=\bm{h}\cdot\hat{\bm{k}}/k^{3}=b_{1}+(b_{2}+b_{3}-2b_{1})Q$ with $Q=\hat{k}_{x}^{2}\hat{k}_{y}^{2}+\hat{k}_{y}^{2}\hat{k}_{z}^{2}+\hat{k}_{z}^{2}\hat{k}_{x}^{2}$. 
In the right-handed basis $(\bm{u}_{1},\bm{u}_{2},\hat{\bm{k}})$, where $\bm{u}_{1,2}$ are the real eigenvectors of $A_{\perp}$ with eigenvalues $\mu_{1,2}=Q\mp\sqrt{Q^{2}-3\hat{k}_{x}^{2}\hat{k}_{y}^{2}\hat{k}_{z}^{2}}$, respectively, Eq.~(\ref{eq: DTA}) becomes
\begin{equation}
    \tilde{D}_{\mathrm{TA}}(\bm{k})=\eta Qk^{2}-\tfrac{1}{2}\eta k^{2}\Delta\mu\,\sigma_{z}+k^{3}f\,\sigma_{y},
    \label{eq: DTA Pauli}
\end{equation}
with $\Delta\mu=\mu_{2}-\mu_{1}\ge0$~\cite{SM}. 
The eigenvalues $\omega_{T,\pm}^{2}\ (=\eta Q k^{2}\pm\sqrt{(\eta k^{2}\Delta\mu/2)^{2}+(k^{3}f)^{2}})$ of Eq.~(\ref{eq: DTA Pauli}) show that, for $\bm{k}\neq 0$, the degeneracy condition for the two TA modes is $\Delta\mu = 0$ and $f = 0$. 
Here, we assume $\eta\neq0$, as is expected by $T$ symmetry, and that the LA mode is the fastest, i.e., $a_1>a_2$ and $a_3>0$~\cite{SM}. 
The degeneracy condition is satisfied only along $\langle100\rangle$ for $b_{1}=0$ and along $\langle111\rangle$ for $s\equiv b_{1}+b_{2}+b_{3}=0$~\cite{SM}. 
For $b_{1}\neq0$ and $s\neq0$, the TA modes $\bm{v}_{T,\pm}$ are therefore split at any $\bm{k}\neq0$, and their monopole charges $C_{T,\pm}$ at the $\Gamma$ point (the Chern numbers on a sphere surrounding $\Gamma$) are well defined. 

To compute $C_{T,\pm}$ (see \cite{SM} for the full derivation), we write the eigenvectors of the two TA modes as $\bm{v}_{T,-}=\cos(\beta/2)\,\bm{u}_{1}-i\sin(\beta/2)\,\bm{u}_{2}$ and $\bm{v}_{T,+}=\sin(\beta/2)\,\bm{u}_{1}+i\cos(\beta/2)\,\bm{u}_{2}$ with $\beta=\text{arg}(\eta\Delta\mu+2ikf)$. 
Their Berry connections, $\mathcal{A}_{T,\pm}=i\bm{v}_{T,\pm}^{\dagger}d\bm{v}_{T,\pm}$, reduce to $\mathcal{A}_{T,\pm}=\pm\sin\beta\,(\bm{u}_{2}\cdot d\bm{u}_{1})$. 
Since $\tan\beta\propto k$ wherever $\Delta\mu\neq0$, $\beta$ vanishes in the limit $k\to0$ except along the 14 axes $\langle111\rangle$ and $\ \langle100\rangle$ [Fig.~\ref{fig: T}(a)].
As the monopole charges do not depend on the radius of the sphere for surface integration, in this limit, they are obtained from small loops around these axes, on which $\sin\beta=\mathrm{sgn}\,f_{j}$ with $f_{j}$ the value of $f$ on the $j$th axis:
\begin{equation}
    C_{T,\pm}=\mp\sum_{j=1}^{14}\iota_{j}\,\mathrm{sgn}\,f_{j},
    \label{eq: Csum}
\end{equation}
where $\iota_{j}$ is the winding number around the $j$th axis, defined by $\oint\bm{u}_{2}\cdot d\bm{u}_{1}=2\pi\iota_{j}$. 
A direct calculation gives $\iota=+1$ around $\langle100\rangle$ and $\iota=-1/2$ around $\langle111\rangle$ [Fig.~\ref{fig: T}(b)], and therefore, Eq.~(\ref{eq: Csum}) becomes 
\begin{equation}
    C_{T,\pm}=\mp\left(6\,\mathrm{sgn}\,b_{1}-4\,\mathrm{sgn}\,s\right)\in\{\pm2,\pm10\}.
    \label{eq: C}
\end{equation}
For $b_{1}s>0$, Eq.~(\ref{eq: C}) gives $|C_{T,\pm}|=2$, whereas for $b_{1}s<0$, it surprisingly gives $|C_{T,\pm}|=10$ [Fig.~\ref{fig: T}(c)].
This value far exceeds the bound $|C|\le4$ for Weyl points enforced by crystal symmetry~\cite{Zhang2020PRBQuadrupleWeyl,Cui2021PRBChargeFour,Yu2022SciBullEncyclopedia,Chen2022NCMaxWeyl}.
Such a large charge arises not at a symmetry-enforced band crossing but at the degeneracy of Goldstone modes, where all fourteen acoustic axes meet. 

\textit{Spherically symmetric limit.}--- 
For $b_{1}s>0$, the parameters can be continuously deformed to $b_{1}=b_{2}=b_{3}\ (>0)$ and $\eta=0$ without closing the TA splitting. 
In this case, the medium becomes spherically symmetric, and Eq.~(\ref{eq: DT}) reduces to
\begin{equation}
    D_{\mathrm{sph}}(\bm{k})=a_{1}k^{2}-a_{3}(\bm{k}\cdot\bm{S})^{2}+bk^{2}(\bm{k}\cdot\bm{S}),
    \label{eq: Dsph}
\end{equation}
with $b\equiv b_{1}=b_{2}=b_{3}$. 
Its eigenfrequencies are given by 
\begin{equation}
    \omega_{\lambda}\simeq \sqrt{a_{1}-a_{3}\bar{\lambda}^{2}}k+\frac{\bar{\lambda} b}{2\sqrt{a_{1}-a_{3}\bar{\lambda}^{2}}}k^{2},
\end{equation}
where $\bar{\lambda}\ (=0,\pm1)$ is the eigenvalue of the helicity $\lambda=\bm{\hat{k}}\cdot\bm{S}$. 
The modes with $\bar{\lambda}=\pm1$ and $\bar{\lambda}=0$ are the TA($\pm$) and LA modes, respectively, and the TA($\pm$) modes split at order $k^{2}$ [Fig.~\ref{fig: T}(d)]. 

In this spherical case, the eigenvectors of the TA($\pm$) and LA modes are $\bm{v}_{\pm}=(\bm{n}_{\theta}\pm i\bm{n}_{\phi})/\sqrt{2}$ and $\bm{v}_{0}=\hat{\bm{k}}$, respectively, where $\bm{n}_{\theta}$ and $\bm{n}_{\phi}$ are the unit vectors in spherical coordinates. 
Therefore, the corresponding Berry curvatures and the monopole charges are given by 
\begin{align}
    \bm{\Omega}_{\bar{\lambda}} = -\frac{\bar{\lambda}}{k^{2}}\bm{\hat{k}},\ C_{\bar{\lambda}} = -2\bar{\lambda}, \label{Eq: Chern number TA1 TA2}
\end{align}
which indicate that TA($+$), TA($-$) and LA have the monopole charge $C_{\bar{\lambda}}=-2$, $2$ and $0$ at the $\Gamma$ point, respectively~\cite{SM}. 
We note that for $b_{1}s<0$, the helicity ordering of the TA modes is reversed between $\langle100\rangle$ and $\langle111\rangle$, so that the parameters cannot be deformed to the spherically symmetric limit without closing the gap. 
The charge $\pm10$ therefore does not appear in the spherically symmetric limit. 

\begin{figure}[t]
    \centering
    \includegraphics[scale=0.45]{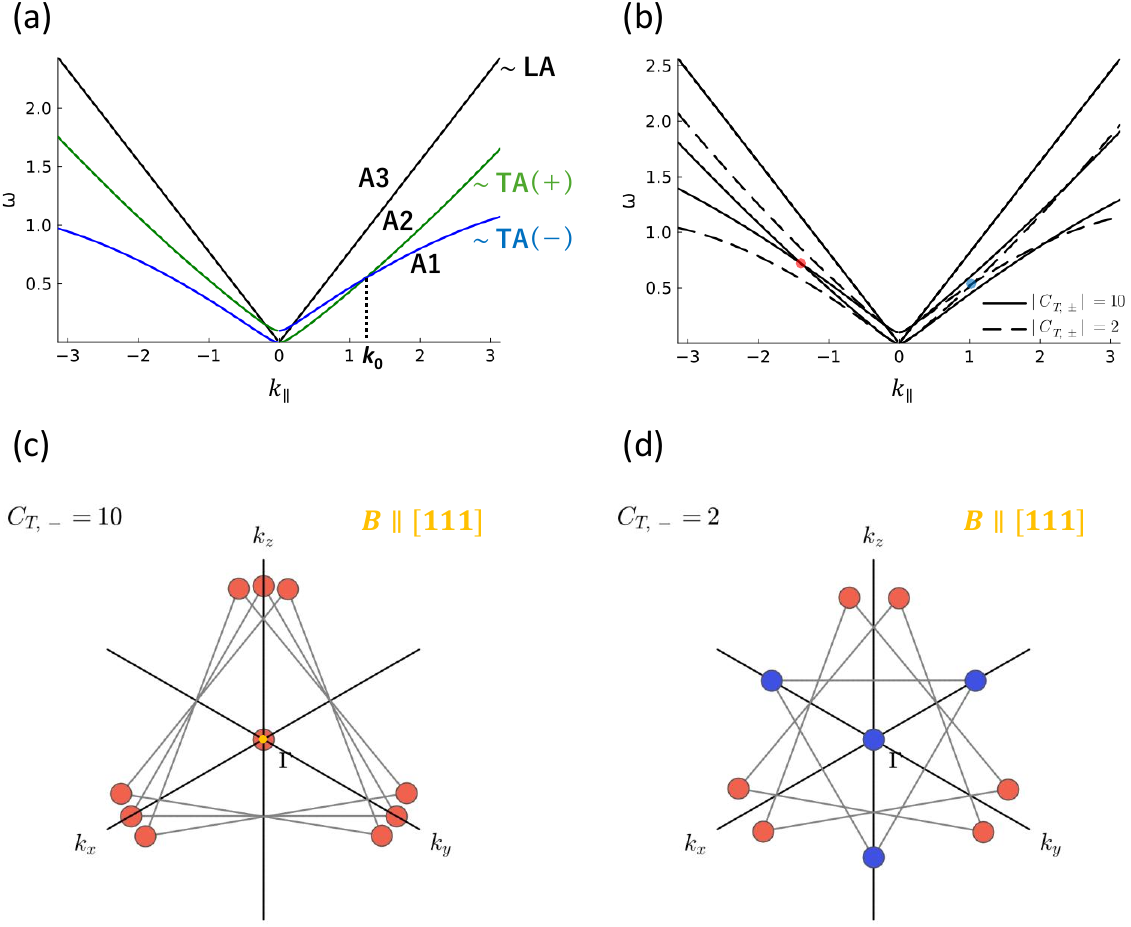}
    \caption{Influence of the magnetic field. (a) Dispersion along $\bm{B}$ in the spherically symmetric limit ($a_{1}=0.6$, $a_{3}=0.4$, $b=0.03$, and $qB/\rho=0.1$). A1 and A2 cross at $\bm{k}_{0}$, and A1, A2, and A3 approach TA($-$), TA($+$), and LA at large $k$. (b) Dispersion along $\bm{B}\parallel[111]$ for point group $T$ with $C_{T,-}=10$ (solid) and $2$ (dashed), i.e., $(b_{2},b_{3})=(-0.05,-0.06)$ and $(0.05,0.06)$, with $a_{1}=0.8$, $a_{2}=0.2$, $a_{3}=0.4$ ($\eta=0.2$), $b_{1}=0.03$, and $qB/\rho=0.1$. Dots represent the crossings of A1 and A2. (c), (d) Weyl points between A1 and A2 for the parameters of (b). Red and blue dots have the charges $+1$ and $-1$ for A1, and gray lines connect those related by the threefold rotation about $\bm{B}$.}
    \label{fig: T2}
\end{figure}

\begin{figure*}[t]
    \centering
    \includegraphics[scale=0.59]{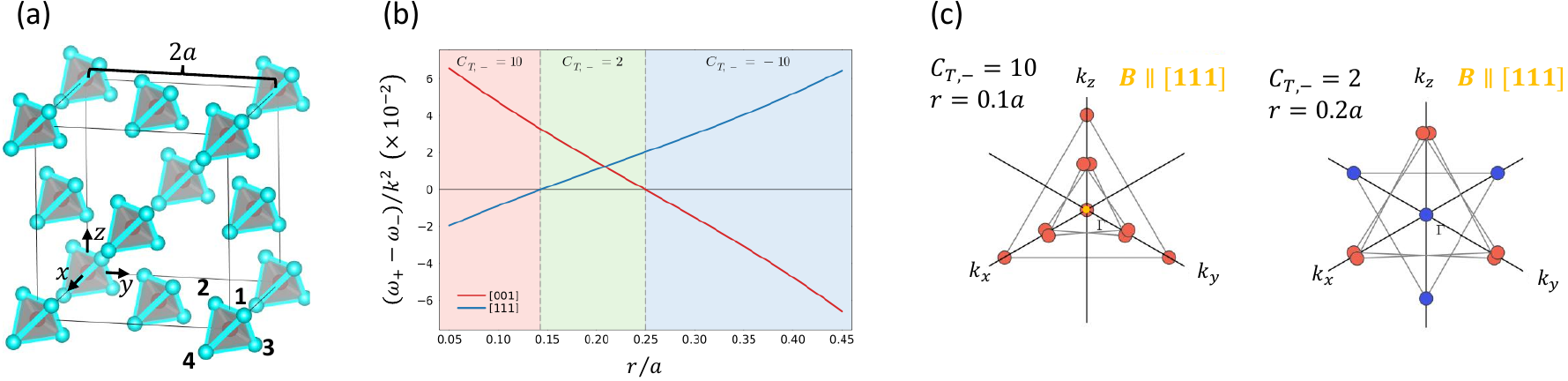}
    \caption{Construction of our lattice model. (a) Configuration of the regular tetrahedrons in our lattice model. The black cube represents the conventional unit cell. (b) Phase diagram of the Chern number $C_{T,-}$ of the lower TA mode as a function of $r$. The red and blue curves show the TA splitting $(\omega_{+}-\omega_{-})/k^{2}$ at small $k$ along $[001]$ and $[111]$, respectively, where $\omega_{\pm}$ are the frequencies of the TA modes with helicity $\pm1$. (c) Weyl points between the lowest and the second-lowest bands under $\bm{B}\parallel[111]$ with $qB/4m=0.001$ for $r=0.1a$ (left) and $r=0.2a$ (right). The red and blue dots have the charges $+1$ and $-1$ for the lowest band, and gray lines connect those related by the threefold rotation about $\bm{B}$. We note that for clarity, the two Weyl points near each $\langle100\rangle$ axis are drawn slightly apart. Six additional Weyl points with zero net charge lie very close to the $\Gamma$ point and are not shown here; their coordinates are given in the Supplemental Material~\cite{SM}.} 
    \label{fig: lattice}
\end{figure*}

\textit{Weyl points under broken time-reversal symmetry.}--- 
To make the topological charge manifest, we incorporate the TRS-breaking effects such as the Lorentz force on charged ions due to the magnetic field and the Coriolis force due to rotation. 
These effects add the term $\dot{\bm{u}}^{T}A\bm{u}$ with a real antisymmetric matrix $A$, to the harmonic Lagrangian~\cite{SM}, and the eigenequation becomes $D(\bm{k})\bm{v}_{\bm{k},\sigma}-2i\omega_{\bm{k},\sigma}A\bm{v}_{\bm{k},\sigma}=\omega_{\bm{k},\sigma}^{2}\bm{v}_{\bm{k},\sigma}$, where $\bm{v}_{\bm{k},\sigma}$ is the eigenvector of mode $\sigma$ with frequency $\omega_{\bm{k},\sigma}$~\cite{Zhang2014PRLPhononAngularMomentum,PhysRevB.103.214302,PhysRevB.96.064106}. 
To make it a Hermitian eigenvalue problem, we rewrite it as $H(\bm{k})\bm{\psi}_{\bm{k},\sigma}=\omega_{\bm{k},\sigma}\bm{\psi}_{\bm{k},\sigma}$~\cite{Zhang2014PRLPhononAngularMomentum,PhysRevB.103.214302,PhysRevB.96.064106}, with
\begin{equation}
    \begin{aligned}
    H(\bm{k}) &= \mqty(0 & iD^{1/2} \\ -iD^{1/2} & -2iA),\\
    \bm{\psi}_{\bm{k},\sigma} &= \mqty(i\omega_{\bm{k},\sigma}^{-1}D^{1/2}\bm{v}_{\bm{k},\sigma} \\ \bm{v}_{\bm{k},\sigma}),
    \end{aligned}
    \label{eq: H}
\end{equation}
which can be regarded as a Schr\"odinger-like equation of phonons. 

As an example of TRS breaking, we consider a uniform magnetic field $\bm{B}$ applied to a metamaterial with charged masses. 
In this case, the matrix $A$ represents the Lorentz-force coupling associated with the magnetic field, and is given by 
\begin{equation}
    A=-\frac{i\omega_{c}}{2}\,\hat{\bm{B}}\cdot\bm{S},
    \label{eq: A}
\end{equation}
with the cyclotron frequency $\omega_{c}=qB/\rho$ where $q$ is the charge density and $\rho$ is the mass density. 
We note that in this case, the two translations perpendicular to $\bm{B}$ become canonically conjugate to each other, which reduces the number of Nambu--Goldstone modes from three to two~\cite{PhysRevLett.108.251602,PhysRevLett.110.091601}. 
As a result, one of the acoustic modes acquires a gap $\omega_{c}$ at the $\Gamma$ point, which lifts the degeneracy of the acoustic modes there. 

We now consider the spherically symmetric case $D(\bm{k})=D_{\mathrm{sph}}(\bm{k})$ with the magnetic field along the $z$ axis. 
In this case, one mode opens a gap at the $\Gamma$ point [Fig.~\ref{fig: T2}(a); see of~\cite{SM}]. 
Meanwhile, the degeneracy between the two lowest acoustic modes with charges $\pm2$ shifts from the $\Gamma$ point to $\bm{k}_{0}=(0,0,k_{0})$ with $k_{0}\propto\sqrt{B}$.  
We note that this node with charges $\pm2$ does not split because the continuous rotational symmetry $C_{\infty}$ about $\bm{B}$ prohibits the $C=\pm2$ node from splitting away from the $\bm{B}$ axis. 

Next, we consider the case of point group $T$ with $D(\bm{k})=D_{T}(\bm{k})$, with $\bm{B}\parallel[111]$ and $\bm{B}\parallel[001]$. 
The dispersion along $\bm{B}\parallel[111]$ for $C_{T,\mp}=\pm2$ and $\pm10$ is shown in Fig.~\ref{fig: T2}(b), and the corresponding distributions of the monopole charges of the lowest band are shown in Figs.~\ref{fig: T2}(c) and (d), respectively. 
Only the threefold rotation around $[111]$ remains for $\bm{B}\parallel[111]$, and the monopoles are $C_{3}$-symmetric. 
The charge at the $\Gamma$ point is no longer carried by a single degeneracy. 
On the other hand, the results for $\bm{B}\parallel[001]$ are given in Supplemental Material~\cite{SM}. 
In all cases, the total charge of all the Weyl points equals the monopole charge at the $\Gamma$ point, and in particular, when $\abs{C_{T,\mp}}=10$, Weyl points of the same sign appear near the acoustic axes. 

\textit{Lattice model.}---
To capture the essential features of the chiral continuum, we construct a lattice model with the chiral SG No.~196 ($F23$) [Fig.~\ref{fig: lattice}(a)]. 
We place rigid regular tetrahedra at the lattice points of the fcc lattice with a cubic lattice constant $2a$, and the tetrahedron at the origin has point masses $m$ at the vertices 1--4, located at $(r,r,r)$, $(-r,-r,r)$, $(-r,r,-r)$, and $(r,-r,-r)$. 
Vertex 1 of the tetrahedron at the origin is connected by a spring of stiffness $\kappa$ to Vertex 2 of the tetrahedron at $(0,a,-a)$, and the location of the other springs are obtained by the symmetry operations of the SG No.~196 ($F23$)~\cite{SM}. 
We derive the dynamical matrix from the kinetic energy of the rigid tetrahedra and the elastic energy of the springs~\cite{SM}. 

As in the continuum, the TA modes split in proportion to $k^{2}$ at small $k$, and we find that the splitting $\omega_{+}-\omega_{-}$ changes sign as a function of the size $r$ of the tetrahedra [Fig.~\ref{fig: lattice}(b)], where $\omega_{\pm}$ are the frequencies of the TA modes with helicity $\pm1$ at wavevectors parallel to $[001]$ or $[111]$. 
Accordingly, the monopole charge of the lower TA mode changes from $C_{T,-}=10$ to $2$ and to $-10$, in agreement with Eq.~(\ref{eq: Csum}). 

Under the magnetic field along $[111]$, the monopole charge at $\Gamma$ splits into Weyl points as in the continuum, while the total charge is conserved [Fig.~\ref{fig: lattice}(c)]. 
The results for $\bm{B}\parallel[001]$ are given in the Supplemental Material~\cite{SM}. 
We note that in the lattice, since the total charge in the Brillouin zone is zero based on the Nielsen--Ninomiya theorem~\cite{Nielsen1981}, the charge at the $\Gamma$ point is compensated by Weyl points elsewhere already at $\bm{B}=0$; their total charge is unchanged by the weak field. 

% ------------------------------------------------------------
% Conclusion
% ------------------------------------------------------------
In conclusion, we constructed a universal theory of acoustic waves in the long-wavelength limit for an acoustic chiral crystal. 
In particular, under the point group $T$, the TA modes at the $\Gamma$ point carries the monopole charge $\pm10$ when the chiral splittings of the TA modes along $\langle100\rangle$ and $\langle111\rangle$ have opposite signs, and $\pm2$ when they have the same sign. 
Our results also apply to the other chiral cubic point group $O$, which contains $T$; the only difference is $b_2=b_3$, so that the charge is again $\pm2$ or $\pm10$.
In particular, in the spherically symmetric limit, where the chiral splitting has the same sign in all directions, the TA modes carry the monopole charges $\pm2$ according to their helicity. 
We have also shown that breaking TRS splits the nontrivial charge at the $\Gamma$ point into Weyl points near the acoustic axes. 

These large monopole charges $\abs{C}=10$, far beyond the bound $\abs{C}\le4$ for symmetry-protected Weyl points in crystal, arise from the crystal symmetry combined with Goldstone modes. 
Correspondingly, we expect ten topological surface arcs to appear, similarly to the Weyl nodes in electronic systems. 
Since these topological modes appear between the two TA modes, we need to make this splitting large, in order to prevent these topological surface modes from being hidden by bulk modes. 
Moreover, the chiral and magnetic terms are the acoustic counterparts of the natural optical activity and the Faraday effect.
Our results, therefore, provide a basis for understanding the microscopic origin common to these responses. 

\begin{acknowledgments}
We thank Y. Suzuki and H. Yoshida for fruitful discussions.
H. Wada is supported by Japan Society for the Promotion of Science (JSPS) KAKENHI Grant No.~25KJ1274 and MEXT Initiative to Establish Next-generation Novel Integrated Circuits Centers (X-NICS) Grant No.~JPJ011438. 
J. K. acknowledges support from JSPS KAKENHI Grant Nos.~25K00962, 25H02149, 23H00091, and 26H02234, and JST ERATO Grant No.~JPMJER2503, Japan.
H. Watanabe is supported from JSPS KAKENHI Grant No.~JP24K00541.
S. M. acknowledges support from JSPS KAKENHI Grant Numbers JP22K18687, JP22H00108, JP24H02230, and JP24H02231. 
\end{acknowledgments}

\textit{AI Use Disclosure.}---The authors used Claude Opus 5.5 (Anthropic) to assist with editing and debugging the Julia codes for the numerical calculations of the Weyl points and for plotting the figure. It was also used to verify the analytic derivations in the Supplemental Material. The authors directed these tasks, verified all codes, derivations, and numerical results independently, and take full responsibility for the content of this Letter.

% ------------------------------------------------------------
% References (inline so no .bib is needed)
% ------------------------------------------------------------
\bibliography{Reference} % 参考文献の行(既存)の後に
\end{document}

\title{Supplemental Material for ``Topological charge of acoustic chiral phonons in structurally chiral media''}
 
\author {Hidetoshi Wada}
\affiliation{
Department of Physics, Institute of Science Tokyo, 2-12-1 Ookayama, Meguro-ku, Tokyo 152-8551, Japan}

\author {Jun-ichiro Kishine}
\affiliation{
Division of Natural and Environmental Sciences, The Open University of Japan, Chiba 261-8586, Japan}

\affiliation{
Institute for Molecular Science, Okazaki, Aichi 444-8585, Japan}

\author {Haruki Watanabe}

\affiliation{
Department of Physics, Hong Kong University of Science and
Technology, Clear Water Bay, Hong Kong, China
}

\affiliation{
Institute for Advanced Study, Hong Kong University of Science and Technology, Clear Water Bay, Hong Kong, China
}

\affiliation{
Center for Theoretical Condensed Matter Physics, Hong Kong
University of Science and Technology, Clear Water Bay, Hong Kong, China
}

\author {Shuichi Murakami}
\affiliation{
Department of Physics, Institute of Science Tokyo, 2-12-1 Ookayama, Meguro-ku, Tokyo 152-8551, Japan}

\affiliation{
Department of Applied Physics, University of Tokyo, 7-3-1 Hongo, Bunkyo-ku, Tokyo 113-8656, Japan \\
}

\affiliation{
International Institute for Sustainability with Knotted Chiral Meta Matter (WPI-SKCM$^{2}$), Hiroshima University, Higashi-hiroshima, Hiroshima 739-0046, Japan}

\affiliation{
Center for Emergent Matter Science, RIKEN, Hirosawa, Wako, Saitama 351-0198, Japan}
 
\maketitle
 
% ============================================================
\section{Effective dynamical matrix of a chiral continuum}
\label{sec: S1}
 
In classical linear elasticity, the dynamical matrix $(D_{\rm c})_{jl}=E_{ijkl}k_{i}k_{k}$ is even in $\bm{k}$, so that it cannot describe the chirality-induced splitting of the TA modes, as noted in the main text.
In this section, we derive the effective dynamical matrix $D_{T}(\bm{k})$ in Eq.~(1) of the main text from the micropolar continuum theory~\cite{Eringen1999Microcontinuum,Nowacki1986Theory}.
 
% ------------------------------------------------------------
\subsection{Micropolar strains and energy density}
\label{sec: S1A}
 
In the micropolar theory, the field of microrotations $\bm{\varphi}(\bm{r},t)=(\varphi_{x},\varphi_{y},\varphi_{z})$ is introduced in addition to the field of displacements $\bm{u}(\bm{r},t)$, and both are associated with a microelement located at the position $\bm{r}$ at time $t$ in the continuum.
The microdeformations of the elements are described by the two linear micropolar strain tensors
\begin{align}
    \varepsilon_{kl} &= \partial_{k}u_{l}-\epsilon_{klm}\varphi_{m},
    \label{eq: S strain}\\
    \gamma_{kl} &= \partial_{k}\varphi_{l},
    \label{eq: S torsion}
\end{align}
where $\epsilon_{klm}$ is the Levi-Civita symbol and the Einstein summation convention is used.
Equation~(\ref{eq: S strain}) represents the deformation associated with the translational displacements after removing the contribution of the microrotations, and is therefore generally asymmetric, unlike the ordinary strain tensor.
Equation~(\ref{eq: S torsion}) represents the deformation associated with the microrotations.
 
In the linear elasticity regime, the strain energy density is a quadratic form of these tensors,
\begin{equation}
    U = \frac{1}{2}A_{klmn}\varepsilon_{kl}\varepsilon_{mn}
      + \frac{1}{2}B_{klmn}\gamma_{kl}\gamma_{mn}
      + C_{klmn}\varepsilon_{kl}\gamma_{mn},
    \label{eq: S U}
\end{equation}
where $A_{klmn}$, $B_{klmn}$, and $C_{klmn}$ are fourth-rank tensors characterizing the elastic response of the medium, with $A_{klmn}=A_{mnkl}$ and $B_{klmn}=B_{mnkl}$.
Since $\varepsilon_{kl}$ is a polar tensor and $\gamma_{kl}$ is an axial one, the last term changes its sign under the inversion, while the other terms do not.
The last term is therefore allowed only in chiral media, and we call it the chiral term.
 
% ------------------------------------------------------------
\subsection{Low-energy effective theory}
\label{sec: S1B}
 
The Lagrangian density of the micropolar continuum is
\begin{equation}
    \mathcal{L} = \frac{1}{2}\rho\dot{\bm{u}}^{2} + \frac{1}{2}\rho j\dot{\bm{\varphi}}^{2}
    - \frac{1}{2}A_{klmn}\varepsilon_{kl}\varepsilon_{mn}
    - \frac{1}{2}B_{klmn}\gamma_{kl}\gamma_{mn}
    - C_{klmn}\varepsilon_{kl}\gamma_{mn},
    \label{eq: S L}
\end{equation}
where $\rho$ and $j$ are the mass density and the microinertia, respectively.
The Euler--Lagrange equations give the equations of motion
\begin{align}
\rho\ddot u_o &= A_{lomn}\,\partial_l(\partial_m u_n-\epsilon_{mns}\varphi_s)
               +C_{lomn}\,\partial_l\partial_m\varphi_n, \\
\rho j\ddot\varphi_o &= \epsilon_{klo}A_{klmn}(\partial_m u_n-\epsilon_{mns}\varphi_s)
               +\epsilon_{klo}C_{klmn}\,\partial_m\varphi_n
               +B_{lomn}\,\partial_l\partial_m\varphi_n \notag\\
 &\quad +C_{mnlo}\,\partial_l(\partial_m u_n-\epsilon_{mns}\varphi_s).
\end{align}
with $o=x,y,z$.
Since the microrotations have a finite gap, the kinetic term $\rho j\dot{\bm{\varphi}}^{2}$ is negligible in the low-energy limit, i.e., $\ddot{\varphi}_{o}=0$.
For the plane-wave form
\begin{equation}
    \bm{u}(\bm{r},t)=\bm{U}e^{-i(\omega t-\bm{k}\cdot\bm{r})},\qquad
    \bm{\varphi}(\bm{r},t)=\bm{\Phi}e^{-i(\omega t-\bm{k}\cdot\bm{r})},
    \label{eq: S plane wave}
\end{equation}
the equations of motion become
\begin{equation}
    \rho\omega^{2}U_{o}=D^{uu}_{om}U_{m}+D^{u\varphi}_{os}\Phi_{s},\qquad
    0=\left(D^{u\varphi}_{mo}\right)^{*}U_{m}+D^{\varphi\varphi}_{os}\Phi_{s},
    \label{eq: S EOM k}
\end{equation}
where
\begin{align}
D^{uu}_{om} &= A_{lonm}k_lk_n, \notag\\
D^{u\varphi}_{os} &= iA_{lomn}\epsilon_{mns}k_l+C_{lons}k_lk_n, \notag\\
D^{\varphi\varphi}_{os} &= M_{os}+B_{lons}k_lk_n
   +i\,(C_{klno}\epsilon_{kls}-C_{klns}\epsilon_{klo})\,k_n, \notag\\
M_{os} &= A_{klmn}\epsilon_{klo}\epsilon_{mns}.
\end{align}
Here, $M_{os}$ represents the gap of the microrotations.
Eliminating $\bm{\Phi}$ from Eq.~(\ref{eq: S EOM k}), we obtain $\omega^{2}\bm{U}=D(\bm{k})\bm{U}$ with the effective dynamical matrix
\begin{equation}
    D_{oj}(\bm{k}) = \frac{1}{\rho}\left\{D^{uu}_{oj}-D^{u\varphi}_{os}\left[\left(D^{\varphi\varphi}\right)^{-1}\right]_{sp}\left(D^{u\varphi}_{jp}\right)^{*}\right\}.
    \label{eq: S Deff}
\end{equation}
In both $D^{u\varphi}$ and $D^{\varphi\varphi}$, the terms with $C_{klmn}$ have one more power of $k$ than those with $A_{klmn}$.
Therefore, the effect of the chirality appears only at the third order in $\bm{k}$ in Eq.~(\ref{eq: S Deff}), and becomes small in the long-wavelength limit. 

% ------------------------------------------------------------
\subsection{Effective dynamical matrix for point group \texorpdfstring{$T$}{T}}
\label{sec: S1C}

The point-group symmetry of a crystal restricts the tensors $A$, $B$, and $C$.
Using the Sirotin (generalized Voigt) notation, a fourth-rank tensor $n_{ijkl}$ is represented by a $9\times9$ matrix by contracting each pair of indices as
\begin{equation}
    \begin{aligned}
        &11\to1,\quad 22\to2,\quad 33\to3,\\
        &23\to4,\quad 31\to5,\quad 12\to6,\\
        &32\to7,\quad 13\to8,\quad 21\to9.
    \end{aligned}
    \label{eq: S Sirotin}
\end{equation}
For point group $T$, Table~20 of Ref.~\cite{sirotin1982crystalphysics} gives $A$ and $B$ in the form of Table~\ref{tab: S AB}, with only five independent components, $n_{11}$, $n_{12}$, $n_{44}$, $n_{47}$, and $n_{77}$ ($n=A,B$).
Table~22 of Ref.~\cite{sirotin1982crystalphysics} gives $C$ in the form of Table~\ref{tab: S C}, with seven independent components, $C_{11}$, $C_{12}$, $C_{21}$, $C_{44}$, $C_{47}$, $C_{74}$, and $C_{77}$.
 
\begin{table}[t]
    \small
    \setlength{\tabcolsep}{2.5pt}
    \begin{minipage}[t]{0.49\textwidth}
        \centering
        \caption{Tensor components of $A_{ijkl}$ and $B_{ijkl}$ ($n=A,B$) for point group $T$. The row index is $ij$ and the column index is $kl$.}
        \label{tab: S AB}
        \begin{tabular}{@{}cccccccccc@{}}
            \toprule
               & 11 & 22 & 33 & 23 & 31 & 12 & 32 & 13 & 21 \\ \midrule
            11 & $n_{11}$ & $n_{12}$ & $n_{12}$ & 0 & 0 & 0 & 0 & 0 & 0 \\
            22 & $n_{12}$ & $n_{11}$ & $n_{12}$ & 0 & 0 & 0 & 0 & 0 & 0 \\
            33 & $n_{12}$ & $n_{12}$ & $n_{11}$ & 0 & 0 & 0 & 0 & 0 & 0 \\
            23 & 0 & 0 & 0 & $n_{44}$ & 0 & 0 & $n_{47}$ & 0 & 0 \\
            31 & 0 & 0 & 0 & 0 & $n_{44}$ & 0 & 0 & $n_{47}$ & 0 \\
            12 & 0 & 0 & 0 & 0 & 0 & $n_{44}$ & 0 & 0 & $n_{47}$ \\
            32 & 0 & 0 & 0 & $n_{47}$ & 0 & 0 & $n_{77}$ & 0 & 0 \\
            13 & 0 & 0 & 0 & 0 & $n_{47}$ & 0 & 0 & $n_{77}$ & 0 \\
            21 & 0 & 0 & 0 & 0 & 0 & $n_{47}$ & 0 & 0 & $n_{77}$ \\
            \bottomrule
        \end{tabular}
    \end{minipage}\hfill
    \begin{minipage}[t]{0.49\textwidth}
        \centering
        \caption{Tensor components of $C_{ijkl}$ for point group $T$. The row index is $ij$ and the column index is $kl$.}
        \label{tab: S C}
        \begin{tabular}{@{}cccccccccc@{}}
            \toprule
               & 11 & 22 & 33 & 23 & 31 & 12 & 32 & 13 & 21 \\ \midrule
            11 & $C_{11}$ & $C_{12}$ & $C_{21}$ & 0 & 0 & 0 & 0 & 0 & 0 \\
            22 & $C_{21}$ & $C_{11}$ & $C_{12}$ & 0 & 0 & 0 & 0 & 0 & 0 \\
            33 & $C_{12}$ & $C_{21}$ & $C_{11}$ & 0 & 0 & 0 & 0 & 0 & 0 \\
            23 & 0 & 0 & 0 & $C_{44}$ & 0 & 0 & $C_{47}$ & 0 & 0 \\
            31 & 0 & 0 & 0 & 0 & $C_{44}$ & 0 & 0 & $C_{47}$ & 0 \\
            12 & 0 & 0 & 0 & 0 & 0 & $C_{44}$ & 0 & 0 & $C_{47}$ \\
            32 & 0 & 0 & 0 & $C_{74}$ & 0 & 0 & $C_{77}$ & 0 & 0 \\
            13 & 0 & 0 & 0 & 0 & $C_{74}$ & 0 & 0 & $C_{77}$ & 0 \\
            21 & 0 & 0 & 0 & 0 & 0 & $C_{74}$ & 0 & 0 & $C_{77}$ \\
            \bottomrule
        \end{tabular}
    \end{minipage}
\end{table}

Substituting the tensor components in Tables~\ref{tab: S AB} and \ref{tab: S C} into Eq.~(\ref{eq: S Deff}) and expanding it up to the third order in $\bm{k}$, we obtain Eq.~(1) of the main text,
\begin{equation}
    \begin{aligned}
        D_{T}(\bm{k}) =& (a_{2}+a_{3})k^{2}+(a_{1}-a_{2}-a_{3})\,\mathrm{diag}(k_{x}^{2},k_{y}^{2},k_{z}^{2})\\
        & -a_{3}(\bm{k}\cdot\bm{S})^{2}+\sum_{i}\left(b_{1}k_{i}^{2}+b_{2}k_{i+1}^{2}+b_{3}k_{i+2}^{2}\right)k_{i}S_{i},
    \end{aligned}
    \label{eq: S DT}
\end{equation}
with the coefficients
\begin{equation}
    \begin{aligned}
        a_{1} &= \frac{A_{11}}{\rho},\qquad
        a_{2} = \frac{A_{47}^{2}-A_{44}A_{77}}{\rho\mathcal{A}_{3}},\qquad
        a_{3} = a_{2}+\frac{A_{12}}{\rho},\\
        b_{1} &= \frac{\mathcal{A}_{1}^{2}C_{77}+\mathcal{A}_{1}\mathcal{A}_{2}(C_{47}+C_{74})+\mathcal{A}_{2}^{2}C_{44}}{\rho\mathcal{A}_{3}^{2}},\\
        b_2&=\frac{\mathcal A_3(\mathcal A_2C_{11}-\mathcal A_1C_{21})-\mathcal A_1\mathcal C_1}{\rho\mathcal A_3^2}, \\
        b_3&=\frac{\mathcal A_3(\mathcal A_1C_{11}-\mathcal A_2C_{12})+\mathcal A_2\mathcal C_1}{\rho\mathcal A_3^2},
    \end{aligned}
    \label{eq: S coefficients}
\end{equation}
where
\begin{equation}
    \begin{aligned}
        &\mathcal{A}_{1}=A_{47}-A_{44},\quad \mathcal{A}_{2}=A_{47}-A_{77},\quad \mathcal{A}_{3}=\mathcal{A}_{1}+\mathcal{A}_{2},\\
        &\mathcal C_1=\mathcal A_1(C_{77}-C_{74})+\mathcal A_2(C_{47}-C_{44}).
    \end{aligned}
    \label{eq: S A123}
\end{equation}
The coefficients $a_{i}$ depend only on $A$, and $b_{i}$ are linear in $C$, so that the last term of Eq.~(\ref{eq: S DT}) vanishes without the chiral term in Eq.~(\ref{eq: S U}). 
 
% ============================================================
\clearpage
\section{Monopole charge for chiral cubic symmetry \texorpdfstring{$T$}{T}}
\label{sec: S2}
In this section, we derive Eq.~(5) of the main text, $C_{T,\pm}=\mp(6\,\sgn b_{1}-4\,\sgn s)$, from the effective dynamical matrix~(\ref{eq: S DT}).
We write $\bm{n}\equiv\hat{\bm{k}}$ and $Q\equiv n_{x}^{2}n_{y}^{2}+n_{y}^{2}n_{z}^{2}+n_{z}^{2}n_{x}^{2}$.
 
% ------------------------------------------------------------
\subsection{Projection onto the TA modes}
\label{sec: S2A}
 
Since $(\bm{k}\cdot\bm{S})\bm{e}=i\bm{k}\times\bm{e}$ for any vector $\bm{e}$, we have $(\bm{k}\cdot\bm{S})^{2}=k^{2}P_{\rm TA}$ with $P_{\rm TA}=1-\bm{n}\bm{n}^{T}$.
Equation~(\ref{eq: S DT}) then becomes
\begin{equation}
    D_{T}(\bm{k}) = a_{2}k^{2} + a_{3}k^{2}\bm{n}\bm{n}^{T} + \eta k^{2}\,\mathrm{diag}(n_{x}^{2},n_{y}^{2},n_{z}^{2}) + \bm{h}(\bm{k})\cdot\bm{S},
    \qquad \eta\equiv a_{1}-a_{2}-a_{3}, \qquad h_{i}=k_{i}(b_{1}k^{2}_{i}+b_{2}k^{2}_{i+1}+b_{3}k^{2}_{i+2}),
    \label{eq: S DT2}
\end{equation}
where $(i, i+1, i+2)$ is a cyclic permutation of $(x,y,z)$. 
The first term is isotropic, and the second term acts only on the LA mode.
The TA modes are split only by the cubic anisotropy (the third term) and by the chiral term (the last term).
Decomposing $\bm{h}$ into the longitudinal and transverse components, $\bm{h}=(\bm{h}\cdot\bm{n})\bm{n}+\bm{h}_{\perp}$, we find that $\bm{h}_{\perp}\cdot\bm{S}$ maps transverse vectors to longitudinal ones and therefore drops out of the projection, whereas $(\bm{h}\cdot\bm{n})(\bm{n}\cdot\bm{S})$ maps transverse vectors to transverse ones. 
Hence the projection of $\bm{h} \cdot \bm{S}$ onto the TA modes is given by $P_{\rm TA}(\bm{h}\cdot\bm{S})P_{\rm TA}=k^{3}f(\bm{n})P_{\rm TA}(\bm{n}\cdot\bm{S})P_{\rm TA}$, where
\begin{equation}
    f(\bm{n}) \equiv \frac{\bm{h}\cdot\bm{n}}{k^{3}}
    = b_{1}\sum_{i}n_{i}^{4} + (b_{2} + b_{3})Q
    = b_{1}+(b_{2}+b_{3}-2b_{1})Q. 
    \label{eq: S f}
\end{equation}
Projecting Eq.~(\ref{eq: S DT2}) onto the transverse plane, we obtain Eq.~(2) of the main text,
\begin{equation}
    D_{\rm TA}(\bm{k}) = a_{2}k^{2} + \eta k^{2}A_{\perp} + k^{3}f(\bm{n})\,(\bm{n}\cdot\bm{S}),
    \qquad A_{\perp}\equiv P_{\rm TA}\,\mathrm{diag}(n_{x}^{2},n_{y}^{2},n_{z}^{2})\,P_{\rm TA}.
    \label{eq: S DTA}
\end{equation}

Here, we assume that $a_1>a_2$ and $a_3>0$, i.e., the LA mode is faster than the TA modes along $\langle100\rangle$ and $\langle111\rangle$. 
In this case, the LA mode is faster than the TA modes in all directions as we numerically confirmed. 
Thus, the projection does not change the Chern numbers, since the subspace of the TA modes can be continuously deformed into the transverse plane without closing the gap.

% ------------------------------------------------------------
\subsection{Degeneracy condition}
\label{sec: S2B}
 
Since $A_{\perp}$ is real symmetric, it has real transverse eigenvectors $\bm{u}_{1}$ and $\bm{u}_{2}$ with eigenvalues $\mu_{1}\leq\mu_{2}$.
For $\bm{u}\perp\bm{n}$, the eigenvalue equation $P_{\rm TA}\,\mathrm{diag}(n^{2}_{x},n^{2}_{y},n^{2}_{z})\,\bm{u}=\mu\bm{u}$ is equivalent to $[\mathrm{diag}(n^{2}_{x},n^{2}_{y},n^{2}_{z})-\mu]\bm{u}=\sigma\bm{n}$ with a constant $\sigma$, so that $u_{i}\propto n_{i}/(n_{i}^{2}-\mu)$.
The condition $\bm{n}\cdot\bm{u}=\sum_{i}n_{i}^{2}/(n_{i}^{2}-\mu)=0$ gives $\mu^{2}-2Q\mu+3n_{x}^{2}n_{y}^{2}n_{z}^{2}=0$, i.e.,
\begin{equation}
    \mu_{1,2}=Q\mp\sqrt{Q^{2}-3n_{x}^{2}n_{y}^{2}n_{z}^{2}},
    \qquad
    \bm{u}_{1,2}\propto\left(\frac{n_{i}}{n_{i}^{2}-\mu_{1,2}}\right)_{i=x,y,z}.
    \label{eq: S mu}
\end{equation}
We choose the signs of $\bm{u}_{1,2}$ so that $(\bm{u}_{1},\bm{u}_{2},\bm{n})$ is right-handed, i.e., $\bm{u}_{1}\times\bm{u}_{2}=\bm{n}$.
Then $(\bm{n}\cdot\bm{S})\bm{u}_{1}=i\bm{u}_{2}$ and $(\bm{n}\cdot\bm{S})\bm{u}_{2}=-i\bm{u}_{1}$, and in the basis $(\bm{u}_{1},\bm{u}_{2})$, Eq.~(\ref{eq: S DTA}) becomes Eq.~(3) of the main text,
\begin{equation}
    \tilde{D}_{\rm TA}(\bm{k}) = \eta Qk^{2} - \frac{1}{2}\eta k^{2}\Delta\mu\,\sigma_{z} + k^{3}f\,\sigma_{y},
    \qquad \Delta\mu\equiv\mu_{2}-\mu_{1}=2\sqrt{Q^{2}-3n_{x}^{2}n_{y}^{2}n_{z}^{2}}\geq0,
    \label{eq: S Pauli}
\end{equation}
with the eigenvalues $\omega_{T,\pm}^{2}=\eta Qk^{2}\pm\sqrt{(\eta k^{2}\Delta\mu/2)^{2}+(k^{3}f)^{2}}$ up to $a_{2}k^{2}$. 
Here we assume $\eta\neq0$, which holds in general under the $T$ (tetrahedral) symmetry.
The TA modes are therefore degenerate only when both $\Delta\mu=0$ and $f=0$ are satisfied. 
The condition $\Delta\mu=0$ is equivalent to 
\begin{equation}
    Q^{2}-3n^{2}_{x}n^{2}_{y}n^{2}_{z}
    = \frac{1}{2}\left[(n^{2}_{x}n^{2}_{y}-n^{2}_{y}n^{2}_{z})^{2}+(n^{2}_{y}n^{2}_{z}-n^{2}_{z}n^{2}_{x})^{2}+(n^{2}_{z}n^{2}_{x}-n^{2}_{x}n^{2}_{y})^{2}\right] = 0,
    \label{eq: S discriminant}
\end{equation}
which leads to $n^{2}_{x}n^{2}_{y}=n^{2}_{y}n^{2}_{z}=n^{2}_{z}n^{2}_{x}$, i.e., $(n^{2}_{x},n^{2}_{y},n^{2}_{z})=(1,0,0)$ and its permutations, or $(\frac{1}{3},\frac{1}{3},\frac{1}{3})$. 
Thus $\Delta\mu=0$ only along the six $\langle100\rangle$ and eight $\langle111\rangle$ directions, which are the acoustic axes of cubic media. 
On these axes, Eq.~(\ref{eq: S f}) gives
\begin{equation}
    f(\langle100\rangle)=b_{1},\qquad f(\langle111\rangle)=\frac{s}{3},\qquad s\equiv b_{1}+b_{2}+b_{3}.
    \label{eq: S f axes}
\end{equation}
For $b_{1}\neq0$ and $s\neq0$, the TA modes are therefore split at any $\bm{k}\neq0$, and their Chern numbers on a sphere surrounding the $\Gamma$ point are well defined.
 
% ------------------------------------------------------------
\subsection{Chern number}
\label{sec: S2C}

The eigenvectors of Eq.~(\ref{eq: S Pauli}) for $\omega_{T,\mp}^{2}$ are 
\begin{equation}
    \begin{aligned}[b]
        \bm{v}_{T,-}=\cos\frac{\beta}{2}\,\bm{u}_{1}-i\sin\frac{\beta}{2}\,\bm{u}_{2}, \quad \bm{v}_{T,+}=\sin\frac{\beta}{2}\,\bm{u}_{1}+i\cos\frac{\beta}{2}\,\bm{u}_{2}, \\
        \cos{\beta}=\frac{\eta\Delta\mu}{\sqrt{(2kf)^{2}+\eta^{2}\Delta\mu^{2}}},\quad\sin{\beta}=\frac{2kf}{\sqrt{(2kf)^{2}+\eta^{2}\Delta\mu^{2}}}. \label{eq: S eigvec}
    \end{aligned}
\end{equation}
The corresponding Berry connections $\mathcal{A}_{T,\pm}=i\bm{v}_{T,\pm}^{\dagger}d\bm{v}_{T,\pm}$ are given by
\begin{equation}
    \mathcal{A}_{T,\pm}=\pm\sin\beta\,(\bm{u}_{2}\cdot d\bm{u}_{1}),
    \label{eq: S Berry connection}
\end{equation}
where we used the orthonormality of the real vectors $\bm{u}_{1}$ and $\bm{u}_{2}$. 
Since $\tan\beta\propto k$ wherever $\Delta\mu\neq0$, $\beta$ vanishes in the limit $k\to0$ except along the fourteen acoustic axes, on which $\Delta\mu=0$ and $\sin\beta=\sgn f_{j}$ for any $k$, where $f_{j}$ is the value of $f$ on the $j$th axis.
The Berry curvature $\mathcal{F}_{T,\pm}=d\mathcal{A}_{T,\pm}$ is therefore concentrated around the axes as $k\to0$, and since the Chern numbers do not depend on the radius of the sphere, they are given by the sum of the contributions from the axes.

The contribution of the $j$th axis is the integral of $\mathcal{F}_{T,\pm}$ over a small disk $D_{j}$ around it.
By Stokes' theorem, this contribution is given by
\begin{equation}
    \int_{D_{j}}\mathcal{F}_{T,\pm}
    = \oint_{\partial D_{j}}\mathcal{A}_{T,\pm}-\oint_{c_{j}}\mathcal{A}_{T,\pm}
    \to \mp\,\sgn f_{j}\oint_{c_{j}}\bm{u}_{2}\cdot d\bm{u}_{1}
    \quad (k\to0),
    \label{eq: S disk}
\end{equation}
where $c_{j}$ is an infinitesimal circle around the axis, which we exclude because $\mathcal{A}_{T,\pm}$ is singular there.
The first term vanishes because $\sin\beta\to0$ on $\partial D_{j}$, and $\sin\beta=\sgn f_{j}$ on $c_{j}$.
Summing over the axes, we obtain Eq.~(4) of the main text,
\begin{equation}
    C_{T,\pm}=\mp\sum_{j=1}^{14}\iota_{j}\,\sgn f_{j},
    \qquad
    \iota_{j}\equiv\frac{1}{2\pi}\oint_{c_{j}}\bm{u}_{2}\cdot d\bm{u}_{1}.
    \label{eq: S Csum}
\end{equation}
The Chern numbers are thus given by the sum over the acoustic axes of the products of the sign of the chiral term, $\sgn f_{j}$, and the winding number $\iota_{j}$ determined by the cubic anisotropy. Indeed, between the two TA modes, which are circularly polarized on the $j$th axis, $\sgn f_{j}$ describes the helicity of the TA mode with higher frequency, and $\iota_{j}$ is the winding of the frame $(\bm{u}_{1},\bm{u}_{2})$ determined by $A_{\perp}$.
 
% ------------------------------------------------------------
\subsection{Winding numbers \texorpdfstring{$\iota_{j}$}{iota}}
\label{sec: S2E}

Since $\bm{u}_{1}$ and $\bm{u}_{2}$ are the eigenvectors of $A_{\perp}$, the winding numbers $\iota_{j}$ are determined by $A_{\perp}$ alone.
Around the $j$th axis, we take a right-handed transverse frame $(\bm{e}_{1},\bm{e}_{2},\bm{n})$ that is smooth across the axis, and write
$\bm{u}_{1}=\cos\psi\,\bm{e}_{1}+\sin\psi\,\bm{e}_{2}$ and $\bm{u}_{2}=-\sin\psi\,\bm{e}_{1}+\cos\psi\,\bm{e}_{2}$.
In this case, $\bm{u}_{2}\cdot d\bm{u}_{1}=d\psi+\bm{e}_{2}\cdot d\bm{e}_{1}$, where the second term is smooth and does not contribute to the integral along the infinitesimal circle $c_{j}$, so that 
\begin{equation}
    \iota_{j}=\frac{1}{2\pi}\oint_{c_{j}}d\psi.
    \label{eq: S iota psi}
\end{equation}
Thus, $\iota_{j}$ represents the winding number of $\bm{u}_{1}$, i.e., the change of $\psi$ divided by $2\pi$, around the $j$th acoustic axis. 
We note that $\iota_{j}$ can be a half-integer, since the eigenvector $\bm{u}_{1}$ is defined only up to sign and may return to $-\bm{u}_{1}$ after one turn around the axis. 

To calculate $d\psi$, we rewrite $A_{\perp}$ as the $2\times2$ real symmetric matrix in the frame $(\bm{e}_{1},\bm{e}_{2})$:
\begin{equation}
    M=\bar{\mu}+a\,\sigma_{z}+b\,\sigma_{x},
    \qquad \bar{\mu}=\frac{\mu_{1}+\mu_{2}}{2},\qquad \rho\equiv\sqrt{a^{2}+b^{2}}=\frac{\Delta\mu}{2},
    \label{eq: S M}
\end{equation}
whose eigenvectors are $U_{1}=(\cos\psi,\sin\psi)^{T}$ and $U_{2}=(-\sin\psi,\cos\psi)^{T}$ with the eigenvalues $\mu_{1}=\bar{\mu}-\rho$ and $\mu_{2}=\bar{\mu}+\rho$.
Differentiating $MU_{1}=\mu_{1}U_{1}$ and multiplying by $U_{2}^{T}$ from the left, we obtain
\begin{equation}
    d\psi=U_{2}^{T}dU_{1}=-\frac{U_{2}^{T}(dM)\,U_{1}}{\Delta\mu}.
    \label{eq: S dpsi}
\end{equation}
The eigenvalue equation gives $\cos2\psi=-a/\rho$ and $\sin2\psi=-b/\rho$, so that $U_{2}^{T}(dM)\,U_{1}=-\sin2\psi\,da+\cos2\psi\,db=(b\,da-a\,db)/\rho$ and
\begin{equation}
    d\psi=\frac{a\,db-b\,da}{2(a^{2}+b^{2})}=\frac{1}{2}\,d\arg z,
    \qquad z\equiv a+ib.
    \label{eq: S dpsi z}
\end{equation}
Therefore,
\begin{equation}
    \iota_{j}=\frac{W_{j}}{2},\qquad W_{j}\equiv\frac{1}{2\pi}\oint_{c_{j}}d\arg z,
    \label{eq: S iota W}
\end{equation}
where $W_{j}$ is the winding number of $z$ around the origin.
Since $|z|=\Delta\mu/2$, $z$ vanishes only on the acoustic axes, i.e., the six $\langle100\rangle$ axes and the eight $\langle111\rangle$ axes. 

Near the $j$th axis $\bm{a}$, we take constant vectors $\bm{t}_{1}$ and $\bm{t}_{2}$ satisfying $\bm{t}_{1}\times\bm{t}_{2}=\bm{a}$, and write
\begin{equation}
    \bm{n}=\cos\delta\,\bm{a}+\sin\delta\,\bm{r},\qquad \bm{r}\equiv\cos\varphi\,\bm{t}_{1}+\sin\varphi\,\bm{t}_{2},
    \label{eq: S n near axis}
\end{equation}
where $\delta$ and $\varphi$ are the polar and azimuthal angles about the axis $\bm{a}$. 
In this case, the circle $c_{j}$ corresponds to $\varphi$ going from $0$ to $2\pi$ at a small fixed $\delta$. 
Correspondingly, $\bm{e}_{1}$ and $\bm{e}_{2}$ are given by
\begin{equation}
    \bm{e}_{1}=\bm{t}_{1}-\delta\cos\varphi\,\bm{a},\qquad
    \bm{e}_{2}=\bm{t}_{2}-\delta\sin\varphi\,\bm{a},
    \label{eq: S frame}
\end{equation}
which is orthonormal and perpendicular to $\bm{n}$ up to $O(\delta^{2})$. 
From Eq.~(\ref{eq: S M}), we obtain
\begin{equation}
    a=\frac{1}{2}\left(\bm{e}_{1}\cdot\Lambda\bm{e}_{1}-\bm{e}_{2}\cdot\Lambda\bm{e}_{2}\right),\qquad
    b=\bm{e}_{1}\cdot\Lambda\bm{e}_{2},
    \label{eq: S ab}
\end{equation}
where $\Lambda(\bm{n})\equiv\mathrm{diag}(n_{x}^{2},n_{y}^{2},n_{z}^{2})$. 

\textit{Around $[001]$.}---In this case, since $\bm{t}_{1}=\hat{\bm{x}}$ and $\bm{t}_{2}=\hat{\bm{y}}$, we have, up to $O(\delta^{2})$,
\begin{equation}
    \Lambda=\mathrm{diag}\left(\delta^{2}\cos^{2}\varphi,\,\delta^{2}\sin^{2}\varphi,\,1\right),\qquad
    \bm{e}_{1}=(1,0,-\delta\cos\varphi),\qquad
    \bm{e}_{2}=(0,1,-\delta\sin\varphi).
    \label{eq: S 001 setup}
\end{equation}
Substituting these into Eq.~(\ref{eq: S ab}), we obtain $a=\delta^{2}\cos2\varphi$ and $b=(\delta^{2}/2)\sin2\varphi$, i.e.,
\begin{equation}
    z=\delta^{2}\left(\cos2\varphi+\frac{i}{2}\sin2\varphi\right).
    \label{eq: S z001}
\end{equation}
As $\varphi$ goes around once, $z$ winds twice counterclockwise around the origin.
Thus $\iota_{\langle100\rangle}=+1$ from Eq.~(\ref{eq: S iota W}).

\textit{Around $[111]$.}---In this case, since $\bm{t}_{1}=(1,-1,0)/\sqrt{2}$ and $\bm{t}_{2}=(1,1,-2)/\sqrt{6}$, we have, up to $O(\delta)$,
\begin{equation}
    \Lambda=\frac{1}{3}+\frac{2\delta}{\sqrt{3}}\,\mathrm{diag}(r_{x},r_{y},r_{z}),\qquad
    \bm{r}=\left(\frac{\cos\varphi}{\sqrt{2}}+\frac{\sin\varphi}{\sqrt{6}},\,
                 -\frac{\cos\varphi}{\sqrt{2}}+\frac{\sin\varphi}{\sqrt{6}},\,
                 -\frac{2\sin\varphi}{\sqrt{6}}\right).
    \label{eq: S 111 setup}
\end{equation}
To first order in $\delta$, the frame~(\ref{eq: S frame}), $\bm{e}_{\alpha}=\bm{t}_{\alpha}-\delta c_{\alpha}\bm{a}$ with $(c_{1},c_{2})=(\cos\varphi,\sin\varphi)$, gives
\begin{equation}
    \bm{e}_{\alpha}\cdot\Lambda\bm{e}_{\beta}
    =\bm{t}_{\alpha}\cdot\Lambda\bm{t}_{\beta}
    -\frac{\delta}{3}\left(c_{\alpha}\,\bm{a}\cdot\bm{t}_{\beta}+c_{\beta}\,\bm{a}\cdot\bm{t}_{\alpha}\right)+O(\delta^{2})
    =\bm{t}_{\alpha}\cdot\Lambda\bm{t}_{\beta}+O(\delta^{2}),
    \label{eq: S 111 replace}
\end{equation}
where we used $\Lambda=1/3+O(\delta)$ in the second term and $\bm{a}\cdot\bm{t}_{\alpha}=0$.
We can thus replace $\bm{e}_{1,2}$ by $\bm{t}_{1,2}$ in Eq.~(\ref{eq: S ab}), and obtain
\begin{equation}
    a=\frac{\delta}{\sqrt{3}}\sum_{i}r_{i}\left(t_{1i}^{2}-t_{2i}^{2}\right)=\frac{\sqrt{2}}{3}\,\delta\sin\varphi,\qquad
    b=\frac{2\delta}{\sqrt{3}}\sum_{i}r_{i}t_{1i}t_{2i}=\frac{\sqrt{2}}{3}\,\delta\cos\varphi,
    \label{eq: S 111 ab}
\end{equation}
i.e.,
\begin{equation}
    z=\frac{\sqrt{2}}{3}\,i\,\delta\,e^{-i\varphi}.
    \label{eq: S z111}
\end{equation}
As $\varphi$ goes around once, $z$ winds once clockwise around the origin.
Thus $\iota_{\langle111\rangle}=-1/2$ from Eq.~(\ref{eq: S iota W}).
 
\textit{Sum over the axes.}---The values of $\iota_{j}$ and $f_{j}$ are the same on the axes related by the symmetry operations of $T$ and by $\bm{n}\to-\bm{n}$, under which $A_{\perp}$ and $f$ are invariant.
Hence all six $\langle100\rangle$ axes have $\iota_{j}=+1$ and $f_{j}=b_{1}$, and all eight $\langle111\rangle$ axes have $\iota_{j}=-1/2$ and $f_{j}=s/3$.
Substituting these into Eq.~(\ref{eq: S Csum}), we obtain Eq.~(5) of the main text,
\begin{equation}
    C_{T,\pm}=\mp\left[6\times(+1)\,\sgn b_{1}+8\times\left(-\frac{1}{2}\right)\sgn s\right]
    =\mp\left(6\,\sgn b_{1}-4\,\sgn s\right)\in\{\pm2,\pm10\}.
    \label{eq: S C}
\end{equation}
When $f$ has the same sign on all the axes, $C_{T,\pm}=\mp2\,\sgn f$.
The charge $\pm10$ arises when the signs of $f$ along $\langle100\rangle$ and $\langle111\rangle$ differ. 

% ============================================================
\clearpage
\section{Spherically symmetric limit}
\label{sec: S3}

In this section, we derive the Chern numbers of the acoustic modes in the spherically symmetric limit, Eq.~(8) of the main text.
For $b_{1}s>0$, the chiral splitting of the TA modes has the same sign along $\langle100\rangle$ and $\langle111\rangle$.
In this case, we can continuously deform the parameters to $\eta=0$ (i.e., $a_{3}=a_{1}-a_{2}$) and $b_{1}=b_{2}=b_{3}\equiv b$ without closing the TA splitting, and Eq.~(\ref{eq: S DT}) becomes Eq.~(6) of the main text,
\begin{equation}
    D_{\rm sph}(\bm{k})=a_{1}k^{2}-a_{3}(\bm{k}\cdot\bm{S})^{2}+bk^{2}(\bm{k}\cdot\bm{S}).
    \label{eq: S Dsph}
\end{equation}
The combination $\bm{k}\cdot\bm{S}$ is a pseudoscalar that couples the polar vector $\bm{k}$ to the axial vector $\bm{S}$; it is odd under inversion and even under time reversal, as is common in chiral materials, e.g., the $\bm{k}\cdot\bm{\sigma}$ coupling for electrons and the Dzyaloshinskii--Moriya interaction for spins~\cite{Togawa2023}.

In spherical coordinates $\bm{k}=k(\sin\theta\cos\phi,\sin\theta\sin\phi,\cos\theta)$, the eigenvectors of the TA($\pm$) and LA modes ($\bar{\lambda}=\pm1$ and $0$) are 
\begin{equation}
    \bm{v}_{\pm}=\frac{1}{\sqrt{2}}\left(\bm{n}_{\theta}\pm i\bm{n}_{\phi}\right),\qquad
    \bm{v}_{0}=\bm{n}_{k},
    \label{eq: S v sph}
\end{equation}
respectively, where $\bm{n}_{k}=\hat{\bm{k}}$, $\bm{n}_{\theta}=(\cos\theta\cos\phi,\cos\theta\sin\phi,-\sin\theta)$, and $\bm{n}_{\phi}=(-\sin\phi,\cos\phi,0)$.
Using $\partial_{\theta}\bm{n}_{\theta}=-\bm{n}_{k}$, $\partial_{\phi}\bm{n}_{\theta}=\cos\theta\,\bm{n}_{\phi}$, $\partial_{\theta}\bm{n}_{\phi}=0$, and $\partial_{\phi}\bm{n}_{\phi}=-\sin\theta\,\bm{n}_{k}-\cos\theta\,\bm{n}_{\theta}$, we obtain the Berry connection $\mathcal{A}_{\bar{\lambda}}=i\bm{v}_{\bar{\lambda}}^{\dagger}d\bm{v}_{\bar{\lambda}}$ as
\begin{equation}
    \mathcal{A}_{\bar{\lambda}}=\bar{\lambda}\cos\theta\,d\phi,
    \label{eq: S A sph}
\end{equation}
and the Berry curvature
\begin{equation}
    \bm{\Omega}_{\bar{\lambda}}
    =i\left\langle\frac{\partial\bm{v}_{\bar{\lambda}}}{\partial\bm{k}}\right|\times\left|\frac{\partial\bm{v}_{\bar{\lambda}}}{\partial\bm{k}}\right\rangle
    =-\frac{2}{k^{2}\sin\theta}\,\mathrm{Im}\left(\partial_{\theta}\bm{v}_{\bar{\lambda}}^{\dagger}\cdot\partial_{\phi}\bm{v}_{\bar{\lambda}}\right)\hat{\bm{k}}
    =-\frac{\bar{\lambda}}{k^{2}}\,\hat{\bm{k}}.
    \label{eq: S Omega sph}
\end{equation}
Integrating it over the sphere surrounding the $\Gamma$ point, we obtain the Chern numbers in Eq.~(8) of the main text,
\begin{equation}
    C_{\bar{\lambda}}=-2\bar{\lambda},
    \label{eq: S C sph}
\end{equation}
i.e., $C=-2$, $0$, and $+2$ for the TA($+$), LA, and TA($-$) modes, respectively.
This agrees with Eq.~(\ref{eq: S C}) for $b_{1}=s/3=b>0$, where the lower and the higher TA modes has $C_{T,-}=+2$ and $C_{T,+}=-2$, respectively. 
 
% ============================================================
\clearpage
\section{Weyl points under broken time-reversal symmetry}
\label{sec: S4}
% ============================================================
 
To incorporate the TRS-breaking effect, we introduce the Hamiltonian [Eq.~(9) of the main text]~\cite{Zhang2014PRLPhononAngularMomentum,PhysRevB.103.214302,PhysRevB.96.064106}
\begin{equation}
    H(\bm{k})=\mqty(0 & iD(\bm{k})^{1/2}\\ -iD(\bm{k})^{1/2} & -2iA),
    \label{eq: S H gyro}
\end{equation}
where $A$ is a real antisymmetric matrix.
As in the main text, we consider a uniform magnetic field $\bm{B}$ applied to a metamaterial with charged masses, for which the Lorentz force gives [Eq.~(10) of the main text]
\begin{equation}
    A=-\frac{i\omega_{c}}{2}\hat{\bm{B}}\cdot\bm{S},\qquad \omega_{c}=\frac{qB}{\rho},
    \label{eq: S A}
\end{equation}
with the charge and mass densities $q$ and $\rho$.
In the following, we apply this Hamiltonian to the spherically symmetric case and to point group $T$, and show that the monopole charge at the $\Gamma$ point moves to Weyl points at finite $\bm{k}$.
 
% ------------------------------------------------------------
\subsection{Spherically symmetric case}
 \label{sec: S4B}
 
\textit{Band structure and Chern numbers.}---
We substitute the spherically symmetric dynamical matrix $D_{\rm sph}(\bm{k})=a_{1}k^{2}-a_{3}(\bm{k}\cdot\bm{S})^{2}+bk^{2}(\bm{k}\cdot\bm{S})$ [Eq.~(\ref{eq: S Dsph})] and $A$ [Eq.~(\ref{eq: S A})] into the Hamiltonian~(\ref{eq: S H gyro}).
Without loss of generality, we take $\bm{B}$ along the $z$ axis.
Since the longitudinal and transverse modes are hybridized by the magnetic field, we refer to the three positive-frequency bands, from the lowest to the highest, as A1, A2, and A3.
For large $k$, they approach TA($-$), TA($+$), and LA, respectively, for $b>0$ [Fig.~2(a) of the main text], and for $b<0$, they approach TA($+$), TA($-$), and LA, respectively. 
 
One of the three bands acquires a gap at the $\Gamma$ point.
This agrees with the fact that under a uniform magnetic field, the displacements $u_{x}$ and $u_{y}$ form a canonically conjugate pair, and the number of Nambu--Goldstone modes changes from three to two~\cite{PhysRevLett.108.251602,PhysRevLett.110.091601}.
Namely, for $\bm{B}\parallel\hat{\bm{z}}$, the two Goldstone modes are the uniform translation along $z$ and the type-B Nambu--Goldstone mode, i.e., the circularly polarized uniform translation in the $xy$ plane, while the third mode is gapped at the cyclotron frequency $|\omega_{c}|$.
Each of the three modes has zero Chern number on a small sphere enclosing $\bm{k}=0$.
 
In the large-$k$ regime, on the other hand, the TA splitting dominates over the gap $|\omega_{c}|$, and the TA modes should have the topological nature found for $\omega_{c}=0$, characterized by the Chern numbers $C=\pm2$ on a sphere enclosing $\bm{k}=0$ [Eq.~(\ref{eq: S C sph})].

Since the Chern numbers vanish on a small sphere, a degeneracy between A1 and A2 must emerge at an intermediate wavevector.
Indeed, A1 and A2 are degenerate at $\bm{k}_{0}=(0,0,k_{0})$ on the $\bm{B}$ axis, and the Chern numbers $(C_{\rm A1},C_{\rm A2})$ on the sphere $|\bm{k}|=R$ change from $(0,0)$ to $(2,-2)$ as $R$ crosses $k_{0}$ (for $b>0$).
The degeneracy point thus moves from $\Gamma$ to $\bm{k}_{0}$ while preserving its monopole charge.
Since the chirality and the broken time-reversal symmetry coexist, the dispersion along $\bm{B}$ is nonreciprocal, $\omega(k_{z})\neq\omega(-k_{z})$, and the degeneracy appears only on one side, at $k_{z}=k_{0}$ with $\sgn k_{0}=\sgn(b\,\omega_{c})$. 
 
\textit{Hamiltonian in the spherical-coordinate representation.}---
To confirm the monopole charge, we construct the effective $\bm{k}\cdot\bm{p}$ Hamiltonian for A1 and A2 near $\bm{k}_{0}$.
We first introduce the $3\times3$ unitary matrices
\begin{equation}
    U(\theta,\phi)=e^{-i\phi S_{z}}e^{-i\theta S_{y}}
    =\mqty(\cos\theta\cos\phi & -\sin\phi & \sin\theta\cos\phi\\
           \cos\theta\sin\phi & \cos\phi & \sin\theta\sin\phi\\
           -\sin\theta & 0 & \cos\theta),\qquad
    V=\mqty(\frac{1}{\sqrt{2}} & \frac{1}{\sqrt{2}} & 0\\
            \frac{i}{\sqrt{2}} & -\frac{i}{\sqrt{2}} & 0\\
            0 & 0 & 1),
    \label{eq: S UV}
\end{equation}
where $\theta$ and $\phi$ are the polar and azimuthal angles of $\bm{k}$.
The columns of $U(\theta,\phi)V$ are the eigenvectors of $\hat{\bm{k}}\cdot\bm{S}$ with eigenvalues $+1$, $-1$, and $0$, i.e., the TA($+$), TA($-$), and LA modes [see Eq.~(\ref{eq: S v sph})], so that they diagonalize $D_{\rm sph}(\bm{k})$.
With the $6\times6$ unitary matrix $\tilde{u}(\theta,\phi)=\mathrm{diag}\left(U(\theta,\phi)V,\,U(\theta,\phi)V\right)$, the Hamiltonian becomes
\begin{equation}
    \tilde{H}(k,\theta)=\tilde{u}(\theta,\phi)^{-1}H(\bm{k})\,\tilde{u}(\theta,\phi)
    =\mqty(0 & \tilde{h}_{12}(k)\\ \tilde{h}_{12}^{\dagger}(k) & \tilde{h}_{22}(\theta)),
    \label{eq: S Htilde}
\end{equation}
where
\begin{equation}
    \tilde{h}_{12}(k)=\mathrm{diag}\left(i\sqrt{a_{2}k^{2}+bk^{3}},\ i\sqrt{a_{2}k^{2}-bk^{3}},\ i\sqrt{a_{1}}k\right),\qquad
    \tilde{h}_{22}(\theta)=\mqty(c\cos\theta & 0 & \frac{c}{\sqrt{2}}\sin\theta\\
                               0 & -c\cos\theta & -\frac{c}{\sqrt{2}}\sin\theta\\
                               \frac{c}{\sqrt{2}}\sin\theta & -\frac{c}{\sqrt{2}}\sin\theta & 0),
    \label{eq: S h12 h22}
\end{equation}
with $a_{2}=a_{1}-a_{3}$ and $c\equiv-\omega_{c}$. 
We note that $\tilde{h}_{22}$ is $-\omega_{c}\hat{\bm{B}}\cdot\bm{S}$ in the helicity basis, and it does not depend on $\phi$, reflecting the rotational symmetry about $\bm{B}$.

\begin{figure}
    \centering
    \includegraphics[scale=0.6]{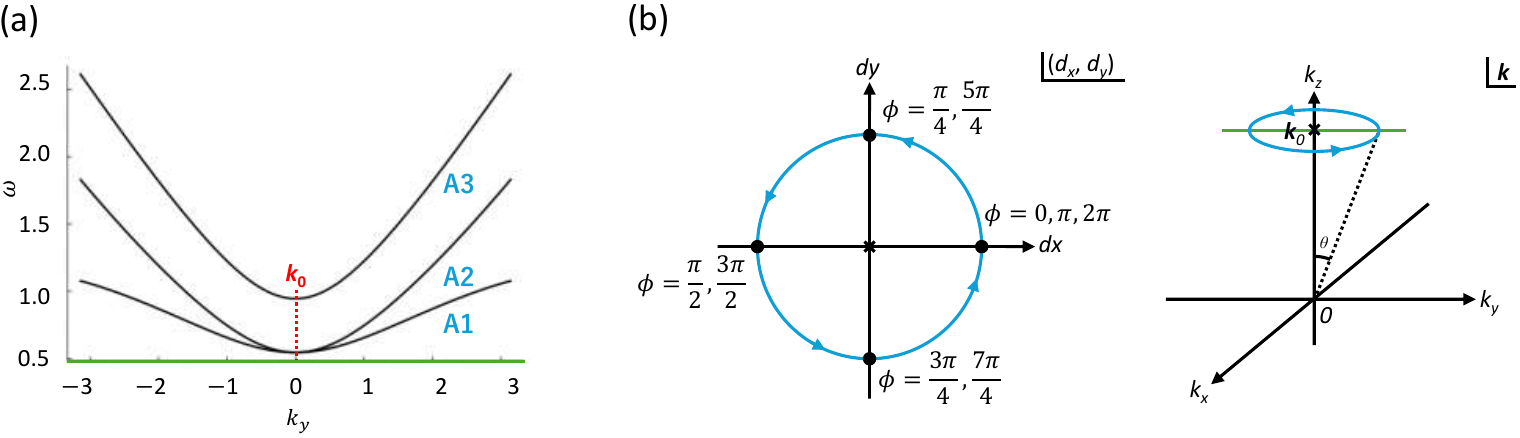}
    \caption{Analytical calculations of the winding number. (a) Phonon band dispersion along the $k_{y}$ axis around $\bm{k}_{0}=(0,0,k_{0})$. The dispersion is isotropic in the $k_{x}-k_{y}$ plane. We set $a_{1}=0.6$, $a_{3}=0.4$, $b=0.03$ and $\omega_{c}=0.1$. (b) Trajectory of $(d_{x}, d_{y})$ in $d_{x}-d_{y}$ plane (left) for the change of $k$ along a circle in $k_{x}-k_{y}$ plane centered at $(0,0,k_{0})$ (right), which represents a winding number of 2.}
    \label{fig:micropolar continuum effective H winding number}
\end{figure}
 
\textit{Degeneracy point.}---
Diagonalizing $\tilde{H}(k_{0},0)$ on the $z$ axis ($\theta=0$) parallel to $\bm{B}$, we obtain the two lowest eigenvalues
\begin{equation}
    E_{\rm A1}=\frac{1}{2}\left(c+\sqrt{c^{2}+4u_{+}^{2}}\right),\qquad
    E_{\rm A2}=\frac{1}{2}\left(-c+\sqrt{c^{2}+4u_{-}^{2}}\right),
    \label{eq: S EA}
\end{equation}
with $u_{\pm}=\sqrt{a_{2}k_{0}^{2}\pm bk_{0}^{3}}$.
By equating $E_{\rm A1}=E_{\rm A2}\ (\equiv K/2)$, we obtain $k_{0}$ to be 
\begin{equation}
    k_{0}=\left(\frac{a_{2}\omega_{c}^{2}}{b^{2}}\right)^{1/4}.
    \label{eq: S k0}
\end{equation}
The corresponding eigenvectors of $\tilde{H}(k_{0},0)$ are
\begin{equation}
    \tilde{\bm{v}}_{\rm A1}=\frac{1}{L_{1}}\left(2iu_{+},0,0,K,0,0\right)^{T},\qquad
    \tilde{\bm{v}}_{\rm A2}=\frac{1}{L_{2}}\left(0,2iu_{-},0,0,K,0\right)^{T},
    \label{eq: S vA}
\end{equation}
with $L_{1}=\sqrt{K^{2}+4u_{+}^{2}}$, $L_{2}=\sqrt{K^{2}+4u_{-}^{2}}$. 
 
\textit{Effective Hamiltonian.}---
We now project $H(\bm{k})=\tilde{u}(\theta,\phi)\tilde{H}(k,\theta)\tilde{u}(\theta,\phi)^{-1}$ onto these two states.
Up to second order in $s\equiv \abs{\bm{k}-\bm{k}_{0}}$ and $\theta$, we obtain
\begin{equation}
    H_{k_{0}}(\bm{k})=\left(\tilde{u}(0,0)\tilde{V}\right)^{\dagger}H(\bm{k})\,\tilde{u}(0,0)\tilde{V}
    =d_{0}(\bm{k})+\bm{d}(\bm{k})\cdot\bm{\sigma},
    \label{eq: S Hk0}
\end{equation}
where $\tilde{V}=[\tilde{\bm{v}}_{\rm A1}\,\tilde{\bm{v}}_{\rm A2}]$ and $\bm{\sigma}=(\sigma_{x},\sigma_{y},\sigma_{z})$ are the Pauli matrices.
The coefficients are
\begin{equation}
    \begin{aligned}[c]
        &d_{0}(\bm{k}) = \frac{K}{4}\left( \frac{U_{1}}{L_{1}^{2}} + \frac{U_{2}}{L_{2}^{2}}\right),\ d_{x}(\bm{k}) = f(s,\theta) \cos{2\phi},\ d_{y}(\bm{k}) = f(s,\theta)\sin{2\phi},\ d_{z}(\bm{k})= \frac{K}{4}\left( \frac{U_{1}}{L_{1}^{2}} - \frac{U_{2}}{L_{2}^{2}}\right)\\
        &f(s,\theta) = -\frac{K}{2L_{1}L_{2}}(a_{+}+a_{-})(u_{+}+u_{-})\theta^{2},\ U_{1} = 2\left(cK+4a_{11}u_{+}-2a_{+}u_{+}\theta^{2}\right),\ U_{2} = 2\left(-cK+4a_{22}u_{-}-2a_{-}u_{-}\theta^{2}\right), \\
        & a_{+} = a_{11} - a_{33},\ a_{-} = a_{22}-a_{33},\ a_{11} = u_{+} + \frac{s}{2u_{+}}\left(2a_{2}k_{0}+3bk_{0}^{2}\right) + \frac{s^{2}}{2}\left(\frac{a_{2}+3bk_{0}}{u_{+}} - \frac{(2a_{2}k_{0}+3bk_{0}^{2})^{2}}{4u_{+}^{3}}\right), \\
        &a_{22} = u_{-} + \frac{s}{2u_{-}}\left(2a_{2}k_{0}-3bk_{0}^{2}\right) + \frac{s^{2}}{2}\left(\frac{a_{2}-3bk_{0}}{u_{-}} - \frac{(2a_{2}k_{0}-3bk_{0}^{2})^{2}}{4u_{-}^{3}}\right),\ a_{33} = \sqrt{a_{1}}(k_{0}+s).
    \end{aligned}
\end{equation}
In this case, the A1 and A2 modes exhibit a quadratic touching at $\bm{k}_{0}$ in the $k_{y}$ axis, as shown in Fig.~\ref{fig:micropolar continuum effective H winding number}(a). 
The components of $d(\bm{k})$ near $\bm{k}_{0}$ are given by
\begin{equation}
    (d_{x},d_{y})\propto(\cos2\phi,\sin2\phi),\qquad d_{z}\propto s_{z}.
    \label{eq: S d}
\end{equation}
Since $(d_{x},d_{y})$ winds twice around $\bm{k}_{0}$ while $d_{z}$ changes sign across $\bm{k}_{0}$, the winding numbers, or equivalently the Chern numbers, of the degeneracy at $\bm{k}_{0}$ for A1 and A2 are $(2,-2)$ [Fig.~\ref{fig:micropolar continuum effective H winding number}(b)]. 
The degeneracy at $\bm{k}_{0}$ is thus a double Weyl point with monopole charge of $2$.
In summary, the reduction of the Nambu--Goldstone modes and the resulting gap $|\omega_{c}|$ move the double Weyl point from $\Gamma$ to $\bm{k}_{0}$ with $k_{0}\propto B^{1/2}$, without splitting it. 

We note that Eq.~(\ref{eq: S Hk0}) is obtained by projecting $H(\bm{k})$ onto only the two states A1 and A2. 
Strictly, $H(\boldsymbol k)$ should be projected onto the three states A1, A2, and A3, since A3 also contributes terms of order $\theta^2$ through its coupling to A1 and A2. 
These terms modify $f(s,\theta)$, but do not change the winding in $\phi$, since the two states have $S_z=\pm1$ and the rotational symmetry $C_\infty$ about $\boldsymbol B$ fixes the $\phi$ dependence to $(\cos2\phi,\sin2\phi)$. 
We therefore neglect these contributions here. 
 
\textit{Crossing between A2 and A3.}---
Along the $\bm{B}$ axis, A2 and A3 also cross [Fig.~2(a) of the main text].
On this axis, all the acoustic modes are characterized by the eigenvalues $\pm1$ of the twofold rotation $C_{2z}$.
The mode polarized along $z$ has $C_{2z}=+1$; it is a Goldstone mode at $\bm{k}=0$ and becomes the LA mode with the highest frequency at large $k$.
The transverse modes have $C_{2z}=-1$.
Since A2 and A3 thus exchange the modes with different $C_{2z}$ eigenvalues, they cross. 
Namely, the crossings between A2 and A3 are of symmetry origin, not due to topology. 
 
% ------------------------------------------------------------
\subsection{Point group \texorpdfstring{$T$}{T}}
\label{sec: S4C}

\begin{figure}[t]
    \centering
    \includegraphics[scale=0.6]{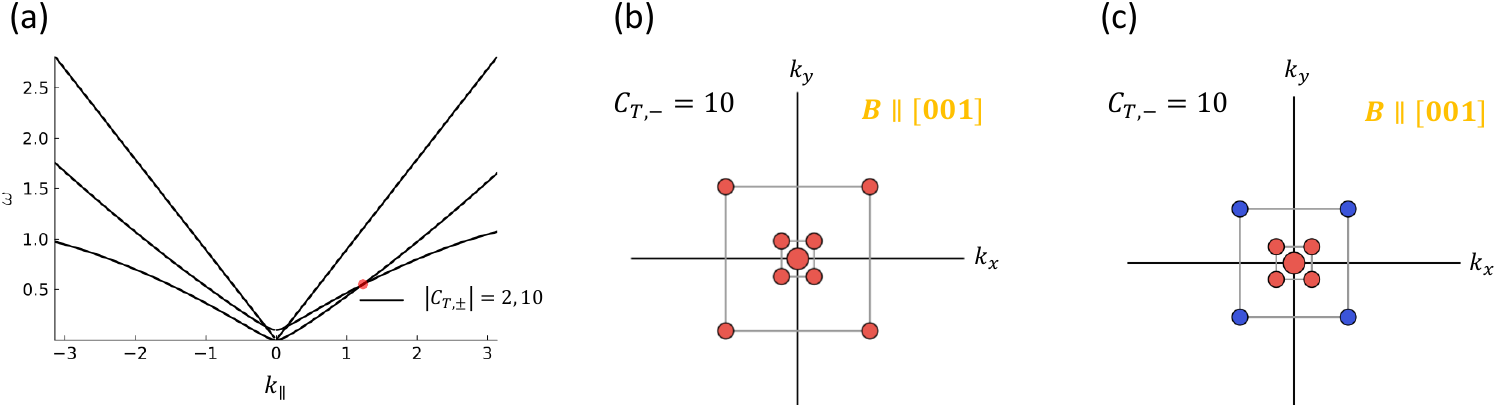}
    \caption{Influence of the magnetic field. (a) Dispersion along $\bm{B}\parallel[001]$ for point group $T$ with $C_{T,-}=10$ and $2$, i.e., $(b2,b3) = (-0.05,-0.06)$ and $(0.05, 0.06)$, with $a1 = 0.8$, $a2 = 0.2$, $a3 = 0.4$, $b1 = 0.03$, and $\omega_{c} = 0.1$. Red dot represents the degeneracy. (b), (c) Weyl points between A1 and A2 for (b) $C_{T,-}=10$ and (c) $C_{T,-}=2$, viewed along $\bm{B}$. Red and blue dots carry the charges $+1$ and $-1$ for A1, and the large red dot at the center is the double Weyl point with charge $+2$ on the $\bm{B}$ axis. Gray lines connect the Weyl points related by the twofold rotation about $\bm{B}$ and the product of time reversal and the twofold rotation about $[100]$.}
    \label{fig:001 continuum}
\end{figure}
 
For point group $T$, we set $D(\bm{k})=D_{T}(\bm{k})$ [Eq.~(\ref{eq: S DT})] and use the same parameters as in Fig.~2 of the main text: $a_{1}=0.8$, $a_{2}=0.2$, $a_{3}=0.4$, $b_{1}=0.03$, and $\omega_{c}=0.1$, with $(b_{2},b_{3})=(-0.05,-0.06)$ for $C_{T,-}=10$ and $(0.05,0.06)$ for $C_{T,-}=2$.
We consider the splitting of the monopole charge at the $\Gamma$ point by the magnetic field along both $[111]$ and $[001]$. 
For $\bm{B}\parallel[111]$, they are shown in Figs.~2(b)--2(d) of the main text. 
For $\bm{B}\parallel[001]$, the phonon band dispersion along $[001]$ is shown in Fig.~\ref{fig:001 continuum}(a), and the distributions of the monopole charges for $C_{T,\pm}=10$ and $2$ are shown in Figs.~\ref{fig:001 continuum}(b) and (c), respectively.  
The corresponding coordinates for $\bm{B}\parallel[111]$ and $\bm{B}\parallel[001]$ are listed in Tables.~\ref{tab: S weyl 111} and \ref{tab: S weyl 001}. 
 
For $\bm{B}\parallel[001]$, the distribution of the Weyl points is understood from the symmetries, namely, $C_{2z}:\ (k_{x},k_{y},k_{z})\rightarrow(-k_{x},-k_{y},k_{z})$, $C_{2x}T:\ (k_{x},k_{y},k_{z})\rightarrow(-k_{x},k_{y},k_{z})$, and $C_{2y}T:\ (k_{x},k_{y},k_{z})\rightarrow(k_{x},-k_{y},k_{z})$. 
The Weyl points off the $\bm{B}$ axis therefore appear in sets of four with the same charge at $(\pm k_{x},\pm k_{y},k_{z})$ [Figs.~\ref{fig:001 continuum}(b) and (c)]. 
In addition, unlike $\bm{B}\parallel[111]$, a double Weyl point with charge $+2$ lies on the $\bm{B}$ axis. 
 
\begin{table}[b]
    \small
    \setlength{\tabcolsep}{3pt}
    \begin{minipage}[b]{0.49\linewidth}
        \centering
        \caption{Coordinates of the Weyl points for $\bm{B}\parallel[111]$. One representative $\bm{k}$ is shown for each set of three; the others are obtained by cyclic permutations of $(k_{x},k_{y},k_{z})$.}
        \label{tab: S weyl 111}
        \begin{ruledtabular}
        \begin{tabular}{cccc}
            $C_{T,-}$ & $(k_{x},k_{y},k_{z})$ & Number & Charge\\ \hline
            $10$ & $(-0.5115,\ 0.4683,\ -0.5111)$ & $3$ & $+1$\\
                 & $(-0.0956,\ 0.0820,\ 0.9549)$ & $3$ & $+1$\\
                 & $(0.9572,\ 0.0850,\ -0.0988)$ & $3$ & $+1$\\
                 & $(-0.8034,\ -0.8034,\ -0.8034)$ & $1$ & $+1$\\ \hline
            $2$  & $(0.4019,\ -0.3517,\ 0.4014)$ & $3$ & $-1$\\
                 & $(-0.0855,\ 0.0989,\ 0.9108)$ & $3$ & $+1$\\
                 & $(0.9122,\ 0.0957,\ -0.0826)$ & $3$ & $+1$\\
                 & $(0.6073,\ 0.6073,\ 0.6073)$ & $1$ & $-1$\\
        \end{tabular}
        \end{ruledtabular}
    \end{minipage}\hfill
    \begin{minipage}[b]{0.49\linewidth}
        \centering
        \caption{Coordinates of the Weyl points for $\bm{B}\parallel[001]$. Each row with $\pm$ shows four Weyl points, one for each choice of the signs of $k_{x}$ and $k_{y}$.}
        \label{tab: S weyl 001}
        \begin{ruledtabular}
        \begin{tabular}{cccc}
            $C_{T,-}$ & $(k_{x},k_{y},k_{z})$ & Number & Charge\\ \hline
            $10$ & $(\pm0.1359,\ \pm0.1476,\ -0.0028)$ & $4$ & $+1$\\
                 & $(\pm0.6066,\ \pm0.6064,\ -0.5805)$ & $4$ & $+1$\\
                 & $(0,\ 0,\ 1.2209)$ & $1$ & $+2$\\ 
            & & & \\ \hline
            $2$  & $(\pm0.1482,\ \pm0.1366,\ 0.0097)$ & $4$ & $+1$\\
                 & $(\pm0.4548,\ \pm0.4545,\ 0.4184)$ & $4$ & $-1$\\
                 & $(0,\ 0,\ 1.2209)$ & $1$ & $+2$\\
            & & & \\
        \end{tabular}
        \end{ruledtabular}
    \end{minipage}
\end{table}

% ============================================================
\clearpage
\section{Lattice model}
\label{sec: S5} 
In the main text, we use a lattice model of rigid regular tetrahedra connected by springs, with the chiral space group No.~196 ($F23$), to confirm the results of the continuum theory in a crystal. 
The translations and rotations of the tetrahedra play the roles of the displacement and the microrotation of the micropolar continuum.
Here we give the details of the model and the results summarized in the main text. 
 
% ------------------------------------------------------------
\subsection{Setup}
\label{sec: S5A}
We consider the fcc lattice with the primitive translation vectors $\bm{a}_{1}=a(0,1,1)$, $\bm{a}_{2}=a(1,0,1)$, and $\bm{a}_{3}=a(1,1,0)$. 
We put a tetrahedron centered at each lattice point $(la,ma,na)$, where $l$, $m$, and $n$ are integers with $l+m+n$ even, and let $A_{lmn}$ denote this tetrahedron. 
The tetrahedron $A_{000}$ has point masses $m$ at the vertices $1$--$4$,
\begin{equation}
    \bm{r}_{01}=(r,r,r),\quad \bm{r}_{02}=(-r,-r,r),\quad \bm{r}_{03}=(-r,r,-r),\quad \bm{r}_{04}=(r,-r,-r),
    \label{eq: S vertices}
\end{equation}
with $r>0$, and the vertices of $A_{lmn}$ are at $(la,ma,na)+\bm{r}_{0I}$. 
Thus, the conventional unit cell of the cube $|x|,|y|,|z|\leq a$ contains four tetrahedra. 

The spring of stiffness $\kappa$ centered at $(0,a/2,r-a/2)$ connects the vertex $1$ of $A_{000}$ and the vertex $2$ of $A_{01\bar{1}}$, and the others are obtained by the symmetry operations of the SG No.~196.
Twelve springs are thus attached to each tetrahedron [Fig.~\ref{fig:S3}(b)]. 
Thus, the centers of the tetrahedra, their vertices, and the centers of the springs are at the Wyckoff positions $4a$, $16e$, and $48h$, respectively [Table~\ref{tab: S WP} and Fig.~\ref{fig:S3}(a)].
We label the spring that connects the vertex $I$ of $A_{lmn}$ and the vertex $J$ of $A_{l+i,m+j,n+k}$ by $\lambda=(I,J,i,j,k)$; the set $\Lambda$ of the twelve springs is listed in Table~\ref{tab: S springs}.
 
\begin{table}[b]
    \small
    \setlength{\tabcolsep}{3pt}
    \begin{minipage}[b]{0.52\linewidth}
        \centering
        \caption{Wyckoff positions (WPs) of $F23$ used in the lattice model. The other coordinates are obtained by adding the face-centering translations $(0,a,a)$, $(a,0,a)$, and $(a,a,0)$. In our model, $x=r$ for $16e$, and $(x,y,z)=(0,a/2,r-a/2)$ for $48h$.}
        \label{tab: S WP}
        \begin{ruledtabular}
        \begin{tabular}{cl}
            WP & Coordinates\\ \hline
            $4a$  & $(0,0,0)$\\
            $16e$ & $(x,x,x)$, $(-x,-x,x)$, $(-x,x,-x)$, $(x,-x,-x)$\\
            $48h$ & $(x,y,z)$, $(-x,-y,z)$, $(-x,y,-z)$, $(x,-y,-z)$,\\
                  & $(z,x,y)$, $(z,-x,-y)$, $(-z,-x,y)$, $(-z,x,-y)$,\\
                  & $(y,z,x)$, $(-y,z,-x)$, $(y,-z,-x)$, $(-y,-z,x)$\\
        \end{tabular}
        \end{ruledtabular}
    \end{minipage}\hfill
    \begin{minipage}[b]{0.45\linewidth}
        \centering
        \caption{Springs $\lambda=(I,J,i,j,k)\in\Lambda$: the spring $\lambda$ connects the vertex $I$ of $A_{lmn}$ and the vertex $J$ of $A_{l+i,m+j,n+k}$.}
        \label{tab: S springs}
        \begin{ruledtabular}
        \begin{tabular}{cccc}
            $\lambda$ & $(I,J,i,j,k)$ & $\lambda$ & $(I,J,i,j,k)$\\ \hline
            $1$ & $(1,2,0,1,-1)$   & $7$  & $(3,1,-1,-1,0)$\\
            $2$ & $(1,3,1,-1,0)$   & $8$  & $(3,2,1,0,-1)$\\
            $3$ & $(1,4,-1,0,1)$   & $9$  & $(3,4,0,1,1)$\\
            $4$ & $(2,1,0,-1,-1)$  & $10$ & $(4,1,-1,0,-1)$\\
            $5$ & $(2,3,1,0,1)$    & $11$ & $(4,2,1,1,0)$\\
            $6$ & $(2,4,-1,1,0)$   & $12$ & $(4,3,0,-1,1)$\\
        \end{tabular}
        \end{ruledtabular}
    \end{minipage}
\end{table}
 
% ------------------------------------------------------------
\subsection{Dynamical matrix}
\label{sec: S5B}

\begin{figure}[t]
    \centering
    \includegraphics[scale=0.5]{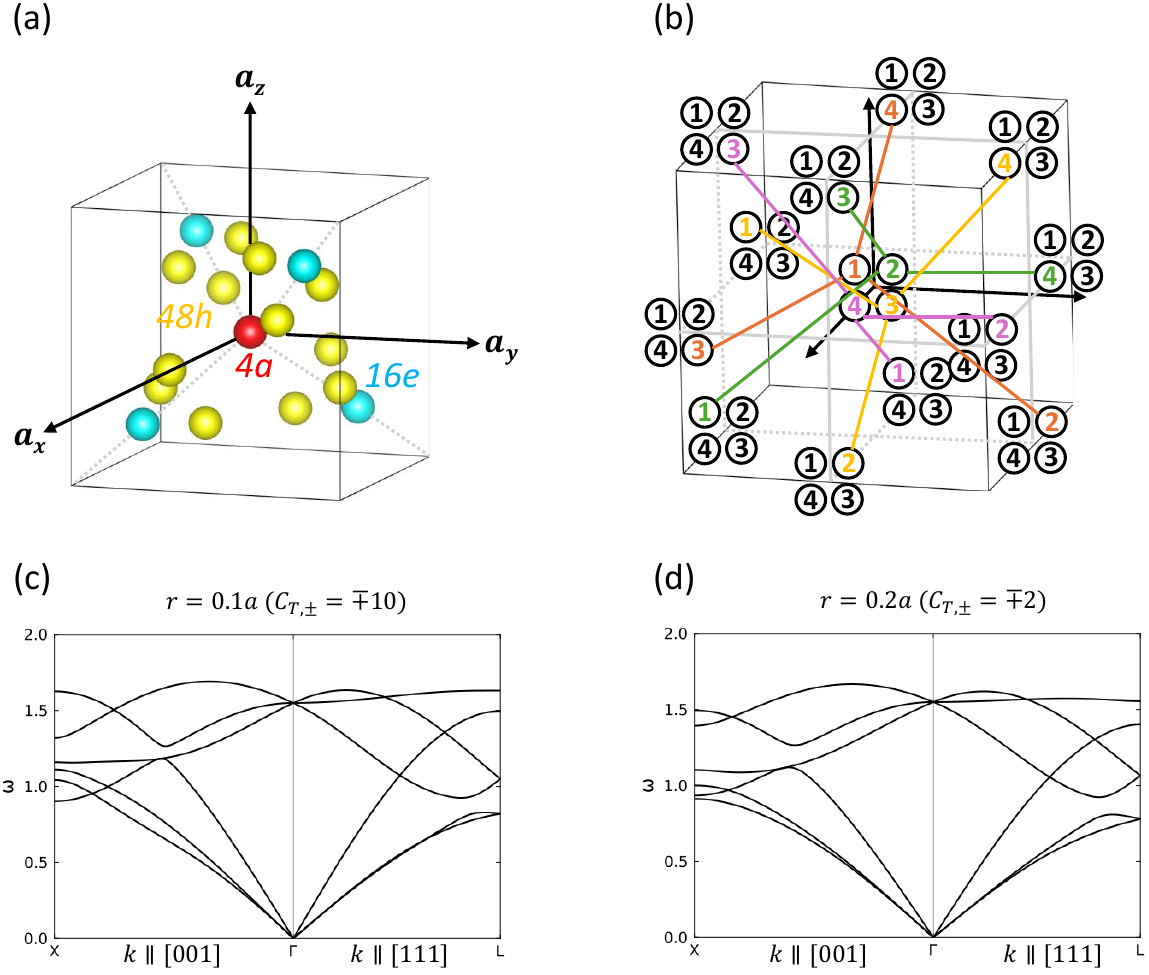}
    \caption{Lattice model. (a) One-eighth of the conventional unit cell of the SG No.~196, with the Wyckoff positions $4a$ (centers of the tetrahedra), $16e$ (vertices), and $48h$ (centers of the springs) in Table~\ref{tab: S WP}. (b) Arrangement of the springs originating from the tetrahedron $A_{000}$ and the vertex labels of the tetrahedra connected by them. The orange, yellow, green and purple lines are the springs, and the springs with the same color originate from the same vertex of $A_{000}$. (c), (d) Phonon band dispersions for (c) $r=0.1a$ ($C_{T,-}=10$) and (d) $r=0.2a$ ($C_{T,-}=2$), along X--$\Gamma$--L with $\mathrm{X}=(0,0,\pi/a)$ and $\mathrm{L}=(\pi/2a)(1,1,1)$, i.e., along $[001]$ and $[111]$. We use $m=0.25$, $\kappa'=0.1$, and $a=1$.}
    \label{fig:S3}
\end{figure}
 
We take the displacement $\bm{R}_{lmn}$ of the center of $A_{lmn}$ and its small rotation angles $\bm{\Theta}_{lmn}$ about the $x$, $y$, and $z$ axes as the degrees of freedom.
By taking up to first order in $\bm{\Theta}_{lmn}$, the displacement of the vertex $I$ of $A_{lmn}$ is given by $\bm{R}_{lmn}+\bm{\Theta}_{lmn}\times\bm{r}_{0I}=\bm{R}_{lmn}+i(\bm{r}_{0I}\cdot\bm{S})\bm{\Theta}_{lmn}$.
The kinetic energy of $A_{lmn}$ is
\begin{equation}
    K_{lmn}=\frac{m}{2}\sum_{I=1}^{4}\left|\dot{\bm{R}}_{lmn}+\dot{\bm{\Theta}}_{lmn}\times\bm{r}_{0I}\right|^{2}
    =\frac{M}{2}\dot{\bm{R}}_{lmn}^{2}+\frac{I_{0}}{2}\dot{\bm{\Theta}}_{lmn}^{2},
    \label{eq: S lattice kinetic}
\end{equation}
where $M\ (=4m)$ and $I_{0}\ (=8mr^{2})$ are the total mass and the moment of inertia, respectively. 
For the spring $\lambda=(I,J,i,j,k)$, we define the vector between its ends in equilibrium as
\begin{equation}
    \bm{f}_{\lambda}=\bm{r}_{0I}-\bm{r}_{0J}-(ia,ja,ka)^{T},
    \label{eq: S f lambda}
\end{equation}
whose length $|\bm{f}_{\lambda}|^{2}=2(a^{2}-2ar+4r^{2})$ is the same for all $\lambda$. 
In this case, the potential energy of $A_{lmn}$ is given by
\begin{equation}
    V_{lmn}=\frac{\kappa'}{2}\sum_{\lambda\in\Lambda}\left[\bm{f}_{\lambda}\cdot\left(\bm{R}_{lmn}-\bm{R}_{l+i,m+j,n+k}+i(\bm{r}_{0I}\cdot\bm{S})\bm{\Theta}_{lmn}-i(\bm{r}_{0J}\cdot\bm{S})\bm{\Theta}_{l+i,m+j,n+k}\right)\right]^{2},
    \qquad \kappa'=\frac{\kappa}{|\bm{f}_{\lambda}|^{2}}, 
    \label{eq: S lattice potential}
\end{equation}
up to first order in the displacement. 
The Lagrangian is $L=\sum_{lmn}(K_{lmn}-V_{lmn})$, and the resulting equations of motion (EOMs) are given by
\begin{equation}
    \begin{aligned}
        M\ddot{\bm{R}}_{lmn} &= -\kappa'\sum_{\lambda\in\Lambda}\bm{f}_{\lambda}\left[\bm{f}_{\lambda}\cdot\bm{\Delta}_{\lambda,lmn}-\bm{f}_{\lambda}\cdot\bm{\Delta}_{\lambda,l-i,m-j,n-k}\right],\\
        I_{0}\ddot{\bm{\Theta}}_{lmn} &= -\kappa'\sum_{\lambda\in\Lambda}\left[(\bm{r}_{0I}\times\bm{f}_{\lambda})\,\bm{f}_{\lambda}\cdot\bm{\Delta}_{\lambda,lmn}-(\bm{r}_{0J}\times\bm{f}_{\lambda})\,\bm{f}_{\lambda}\cdot\bm{\Delta}_{\lambda,l-i,m-j,n-k}\right],
    \end{aligned}
    \label{eq: S lattice EOM real}
\end{equation}
where $\bm{\Delta}_{\lambda,lmn}=\bm{R}_{lmn}-\bm{R}_{l+i,m+j,n+k}+\bm{\Theta}_{lmn}\times\bm{r}_{0I}-\bm{\Theta}_{l+i,m+j,n+k}\times\bm{r}_{0J}$ is the relative displacement of the two ends of the spring $\lambda$ that connects the vertex $I$ of $A_{lmn}$ and the vertex $J$ of $A_{l+i,m+j,n+k}$.
By substituting the plane-wave ansatz:  $\bm{R}_{lmn}=\bm{R}\,e^{i(\bm{k}\cdot\bm{x}_{lmn}-\omega t)}$ and $\bm{\Theta}_{lmn}=\bm{\Theta}\,e^{i(\bm{k}\cdot\bm{x}_{lmn}-\omega t)}$ with $\bm{x}_{lmn}=a(l,m,n)$ into the EOMs, we obtain the eigenvalue equation 
\begin{equation}
    \omega^{2}\mathcal{M}\bm{\Psi}=D_{\rm lattice}(\bm{k})\bm{\Psi},\qquad
    \bm{\Psi}=\mqty(\bm{R}\\ \bm{\Theta}),\qquad
    \mathcal{M}=\mathrm{diag}(M,M,M,I_{0},I_{0},I_{0}),
    \label{eq: S lattice EOM}
\end{equation}
with the following dynamical matrix:
\begin{equation}
    D_{\rm lattice}(\bm{k})=\mqty(D_{RR} & D_{R\Theta}\\ D_{R\Theta}^{\dagger} & D_{\Theta\Theta}),
\end{equation}
where $\varphi_{\lambda}=a(k_{x}i+k_{y}j+k_{z}k)$ and
\begin{equation}
    \begin{aligned}
        D_{RR}(\bm{k}) &= 2\kappa'\sum_{\lambda}\bm{f}_{\lambda}\bm{f}_{\lambda}^{T}\left(1-\cos\varphi_{\lambda}\right),\\
        D_{R\Theta}(\bm{k}) &= -2\kappa'\sum_{\lambda}\sin\frac{\varphi_{\lambda}}{2}\,\bm{f}_{\lambda}\bm{f}_{\lambda}^{T}\left[\left(\bm{r}_{0I}e^{-i\varphi_{\lambda}/2}-\bm{r}_{0J}e^{i\varphi_{\lambda}/2}\right)\cdot\bm{S}\right],\\
        D_{\Theta\Theta}(\bm{k}) &= \kappa'\sum_{\lambda}\Bigl[(\bm{r}_{0I}\cdot\bm{S})\bm{f}_{\lambda}\bm{f}_{\lambda}^{T}(\bm{r}_{0I}\cdot\bm{S})+(\bm{r}_{0J}\cdot\bm{S})\bm{f}_{\lambda}\bm{f}_{\lambda}^{T}(\bm{r}_{0J}\cdot\bm{S})\\
        &\qquad\quad -e^{i\varphi_{\lambda}}(\bm{r}_{0I}\cdot\bm{S})\bm{f}_{\lambda}\bm{f}_{\lambda}^{T}(\bm{r}_{0J}\cdot\bm{S})-e^{-i\varphi_{\lambda}}(\bm{r}_{0J}\cdot\bm{S})\bm{f}_{\lambda}\bm{f}_{\lambda}^{T}(\bm{r}_{0I}\cdot\bm{S})\Bigr]. 
    \end{aligned}
    \label{eq: S lattice D}
\end{equation}
We fix $m=0.25$, $\kappa'=0.1$, and $a=1$, and vary $r$, which is the only parameter that affects the topology. 
The resulting phonon dispersions for $r=0.1a$ and $0.2a$ are shown in Figs.~\ref{fig:S3}(c) and \ref{fig:S3}(d). 
 
% ------------------------------------------------------------
\subsection{Transition of Monopole charge}
\label{sec: S5C}
In this subsection, we analytically derive the transition of the monopole charge from the correspondence between the lattice model and the micropolar continuum. 
Since the rotational modes are gapped [Figs.~\ref{fig:S3}(c) and \ref{fig:S3}(d)], in the long-wavelength limit, we can eliminate $\bm{\Theta}$ and derive the low-energy effective dynamical matrix, as in the micropolar continuum [Eq.~(\ref{eq: S Deff})]:
\begin{equation}
    D_{\rm eff}(\bm{k})=\frac{1}{M}\left[D_{RR}-D_{R\Theta}D_{\Theta\Theta}^{-1}D_{R\Theta}^{\dagger}\right],
    \label{eq: S lattice Deff}
\end{equation}
where 
\begin{equation}
    D_{RR}=\kappa'\sum_{\lambda}\bm{g}_{\lambda}\bm{g}_{\lambda}^{\dagger},\qquad
    D_{R\Theta}=\kappa'\sum_{\lambda}\bm{g}_{\lambda}\bm{w}_{\lambda}^{\dagger},\qquad
    D_{\Theta\Theta}=\kappa'\sum_{\lambda}\bm{w}_{\lambda}\bm{w}_{\lambda}^{\dagger},
    \label{eq: S lattice gram}
\end{equation}
with
\begin{equation}
    \bm{g}_{\lambda}=-2\sin\frac{\varphi_{\lambda}}{2}\,\bm{f}_{\lambda},\qquad
    \bm{w}_{\lambda}=\left[\left(e^{i\varphi_{\lambda}/2}\bm{r}_{0I}-e^{-i\varphi_{\lambda}/2}\bm{r}_{0J}\right)\cdot\bm{S}\right]\bm{f}_{\lambda}
    =i\left(e^{i\varphi_{\lambda}/2}\bm{r}_{0I}-e^{-i\varphi_{\lambda}/2}\bm{r}_{0J}\right)\times\bm{f}_{\lambda}.
    \label{eq: S lattice gw}
\end{equation}

Using $e^{\pm i\varphi/2}=1\pm i\varphi/2+O(\varphi^{2})$, we expand Eq.~(\ref{eq: S lattice gw}) to first order in $k$ as 
\begin{equation}
    \bm{g}_{\lambda}=-\varphi_{\lambda}\bm{f}_{\lambda},\qquad
    \bm{w}_{\lambda}=i\bm{c}_{\lambda}-\frac{\varphi_{\lambda}}{2}\bm{e}_{\lambda},
    \label{eq: S lattice gw expansion}
\end{equation}
where
\begin{equation}
    \bm{c}_{\lambda}=(\bm{r}_{0I}-\bm{r}_{0J})\times\bm{f}_{\lambda},\qquad
    \bm{e}_{\lambda}=(\bm{r}_{0I}+\bm{r}_{0J})\times\bm{f}_{\lambda}.
\end{equation}
Substituting Eq.~(\ref{eq: S lattice gw expansion}) into Eq.~(\ref{eq: S lattice gram}), we expand the blocks as 
\begin{equation}
    D_{RR}=D_{RR}^{(2)}+\cdots,\quad D_{R\Theta}=D_{R\Theta}^{(1)}+D_{R\Theta}^{(2)}+\cdots,\quad D_{\Theta\Theta}=\theta_{0}+D_{\Theta\Theta}^{(1)}+\cdots,
\end{equation}
where the superscripts represent the order in $\bm{k}$ and
\begin{equation}
    \begin{aligned}
        D_{RR}^{(2)} &= \kappa'\sum_{\lambda}\varphi_{\lambda}^{2}\bm{f}_{\lambda}\bm{f}_{\lambda}^{T},\\
        D_{R\Theta}^{(1)} &= i\kappa'\sum_{\lambda}\varphi_{\lambda}\bm{f}_{\lambda}\bm{c}_{\lambda}^{T},\qquad
        D_{R\Theta}^{(2)} = \frac{\kappa'}{2}\sum_{\lambda}\varphi_{\lambda}^{2}\bm{f}_{\lambda}\bm{e}_{\lambda}^{T},\\
        \theta_{0} &= \kappa'\sum_{\lambda}\bm{c}_{\lambda}\bm{c}_{\lambda}^{T},\qquad
        D_{\Theta\Theta}^{(1)} = \frac{i\kappa'}{2}\sum_{\lambda}\varphi_{\lambda}\left(\bm{e}_{\lambda}\bm{c}_{\lambda}^{T}-\bm{c}_{\lambda}\bm{e}_{\lambda}^{T}\right).
    \end{aligned}
    \label{eq: S lattice expansion}
\end{equation}
Here, since $|\bm{c}_{\lambda}|^{2}=12r^{2}a^{2}$ for all $\lambda$, we obtain $\theta_{0}=48\kappa' r^{2}a^{2}$.
Since $\theta_{0}$ is proportional to the unit matrix, the inverse matrix is expanded as
\begin{equation}
    D_{\Theta\Theta}^{-1}=\frac{1}{\theta_{0}}-\frac{1}{\theta_{0}^{2}}D_{\Theta\Theta}^{(1)}+\cdots.
    \label{eq: S lattice DTT inv}
\end{equation}

Substituting Eqs.~(\ref{eq: S lattice expansion}) and (\ref{eq: S lattice DTT inv}) into Eq.~(\ref{eq: S lattice Deff}), we obtain $D_{\rm eff}=D_{\rm eff}^{(2)}+D_{\rm eff}^{(3)}+\cdots$ with
\begin{equation}
    \begin{aligned}
        D_{\rm eff}^{(2)} &= \frac{1}{M}\left[D_{RR}^{(2)}-\frac{1}{\theta_{0}}D_{R\Theta}^{(1)}D_{R\Theta}^{(1)\dagger}\right],\\
        D_{\rm eff}^{(3)} &= -\frac{1}{M\theta_{0}}\left[D_{R\Theta}^{(1)}D_{R\Theta}^{(2)\dagger}+D_{R\Theta}^{(2)}D_{R\Theta}^{(1)\dagger}\right]
        +\frac{1}{M\theta_{0}^{2}}D_{R\Theta}^{(1)}D_{\Theta\Theta}^{(1)}D_{R\Theta}^{(1)\dagger}.
    \end{aligned}
    \label{eq: S lattice Deff23}
\end{equation}
By comparing with Eq.~(\ref{eq: S DT}), $D_{\rm eff}^{(2)}$ and $D_{\rm eff}^{(3)}$ correspond to the elastic and chiral terms, respectively.
Since $D_{\rm eff}^{(3)}$ is purely imaginary and antisymmetric, it can be written as $D_{\rm eff}^{(3)}=\bm{h}(\bm{k})\cdot\bm{S}$ with $h_{l}=(i/2)\epsilon_{ljk}[D_{\rm eff}^{(3)}]_{jk}$. 
Using Eq.~(\ref{eq: S lattice expansion}), we obtain
\begin{equation}
    \begin{aligned}
        \bm{h}(\bm{k}) =\ &\frac{\kappa'^{2}}{2M\theta_{0}}\sum_{\lambda\mu}\varphi_{\lambda}\varphi_{\mu}^{2}\,(\bm{c}_{\lambda}\cdot\bm{e}_{\mu})\,\bm{f}_{\lambda}\times\bm{f}_{\mu}\\
        &-\frac{\kappa'^{3}}{4M\theta_{0}^{2}}\sum_{\lambda\mu\nu}\varphi_{\lambda}\varphi_{\mu}\varphi_{\nu}
        \left[(\bm{c}_{\lambda}\cdot\bm{e}_{\nu})(\bm{c}_{\nu}\cdot\bm{c}_{\mu})-(\bm{c}_{\lambda}\cdot\bm{c}_{\nu})(\bm{e}_{\nu}\cdot\bm{c}_{\mu})\right]\bm{f}_{\lambda}\times\bm{f}_{\mu}.
    \end{aligned}
    \label{eq: S lattice h}
\end{equation}
Summing Eq.~(\ref{eq: S lattice h}) over the twelve springs for $\bm{n}\parallel[001]$ and $[111]$, we obtain [Eq.~(\ref{eq: S f axes})]
\begin{equation}
    b_{1}=\frac{4\kappa'a^{2}}{9M}\left(a-4r\right)\left(a^{2}-2ar+4r^{2}\right),\qquad
    s=\frac{4\kappa'a^{2}}{9M}\left(7r-a\right)\left(a^{2}-2ar+4r^{2}\right).
    \label{eq: S lattice b1 s}
\end{equation}
Since $a^{2}-2ar+4r^{2}=(a-r)^{2}+3r^{2}>0$, $b_{1}$ and $s$ change sign at $r=a/4$ and $r=a/7$, respectively, and Eq.~(5) of the main text gives $C_{T,-}=10$ for $r<a/7$, $2$ for $a/7<r<a/4$, and $-10$ for $r>a/4$, in agreement with the numerical results in Fig.~3(b) of the main text. 

\begin{figure}[t]
    \centering
    \includegraphics[scale=0.57]{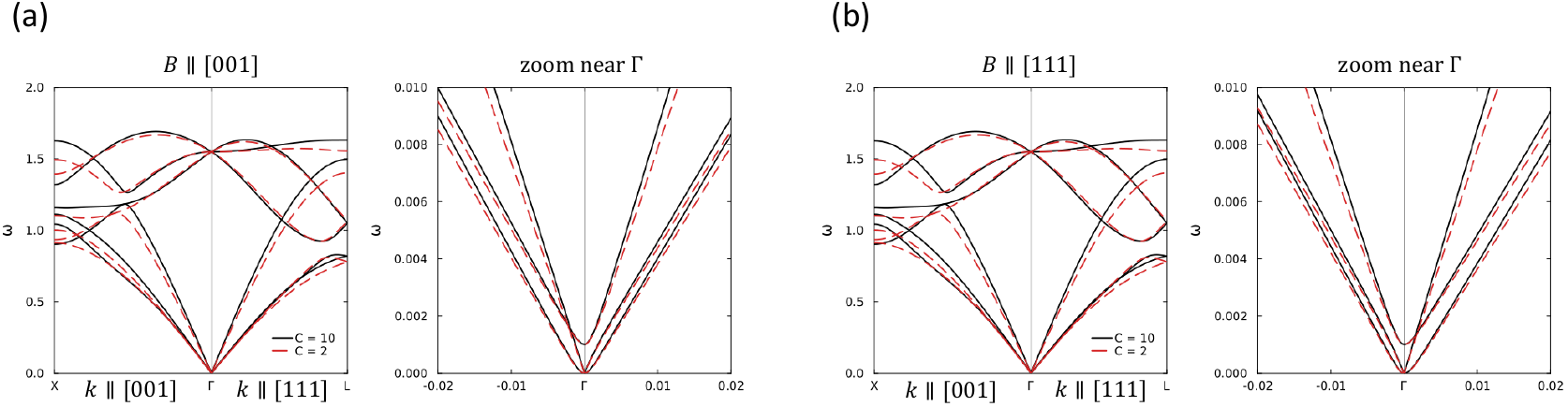}
    \caption{Phonon band dispersions of the lattice model under the magnetic field. (a) $\bm{B}\parallel[001]$ and (b) $\bm{B}\parallel[111]$ with $\omega_{c}=0.001$, along $X$--$\Gamma$--$L$ as in Fig.~\ref{fig:S3}. The black and red lines are for $r=0.1a$ ($C_{T,-}=10$) and $r=0.2a$ ($C_{T,-}=2$), respectively. The right panels are enlarged views near the $\Gamma$ point.}
    \label{fig: Bands_B}
\end{figure}
 
% ------------------------------------------------------------
\subsection{Weyl points under the magnetic field}
\label{sec: S5D}

We apply the magnetic field to the translations of the tetrahedra having the total charge $Q$ and the total mass $M=4m$ of a tetrahedron, i.e., $-2iA=-\omega_{c}\hat{\bm{B}}\cdot\bm{S}$ with $\omega_{c}=QB/M$. 
Here we set $m=0.25$, $\kappa'=0.1$, $a=1$, and $\omega_{c}=0.001$. 
The resulting phonon band dispersions are shown in Figs.~\ref{fig: Bands_B}(a) for $\bm{B}\parallel[001]$ and (b) for $\bm{B}\parallel[111]$. 
Near the $\Gamma$ point, one acoustic mode acquires a gap of $\omega_{c}$, as in the continuum. 

\begin{figure}[t]
    \centering
    \includegraphics[scale=0.7]{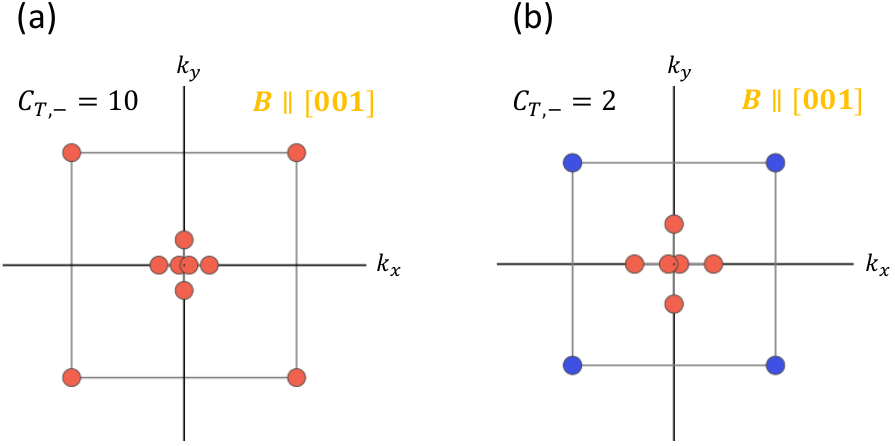}
    \caption{Weyl points in the lattice model for $\bm{B}\parallel[001]$, viewed along $\bm{B}$, for (a) $r=0.1a$ ($C_{T,-}=10$) and (b) $r=0.2a$ ($C_{T,-}=2$). The red and blue dots have the charges $+1$ and $-1$, respectively. The gray lines connect the Weyl points related by $C_{2z}$, $C_{2x}T$, and $C_{2y}T$. The two Weyl points near the $k_{z}$ axis are drawn slightly apart.}
    \label{fig: Monopole charges}
\end{figure}

The coordinates and charges of the Weyl points for $r=0.1a$ ($C_{T,-}=10$) and $r=0.2a$ ($C_{T,-}=2$) are listed in Tables~\ref{tab: S lattice weyl 001} and \ref{tab: S lattice weyl 111}, and their distributions for $\bm{B}\parallel[001]$ and $[111]$ are shown in Fig.~\ref{fig: Monopole charges} and in Fig.~3(c) of the main text, respectively. 
In all cases, the monopole charge at the $\Gamma$ point splits into Weyl points with charges $\pm1$, whose total equals $C_{T,-}$, as in the continuum. 
For $\boldsymbol B\parallel[111]$, six additional Weyl points with zero net charge appear very close to the $\Gamma$ point (Table~\ref{tab: S lattice weyl 111}).

We note that for $\bm{B}\parallel[001]$, unlike the continuum, which exhibits a double Weyl point with charge $+2$ on the $[001]$ axis, the lattice model exhibits two Weyl points with charge $+1$ slightly off the axis [Fig.~\ref{fig: Monopole charges}].
This splitting is caused by terms of fourth and higher orders in $\bm{k}$, which are neglected in the continuum. 

\begin{table}[t]
    \small
    \setlength{\tabcolsep}{3pt}
    \begin{minipage}[t]{0.49\linewidth}
        \centering
        \caption{Coordinates of the Weyl points in the lattice model for $\bm{B}\parallel[001]$ (in units of $1/a$). Each row with $\pm$ stands for the Weyl points obtained by changing the signs of the components with $\pm$, which have the same charge.}
        \label{tab: S lattice weyl 001}
        \begin{ruledtabular}
        \begin{tabular}{cccc}
            $r/a$ & $(k_{x},k_{y},k_{z})$ & Number & Charge\\ \hline
            $0.1$ & $(\pm0.0337,\ 0,\ 0.0014)$ & $2$ & $+1$\\
                  & $(0,\ \pm0.0337,\ 0.0014)$ & $2$ & $+1$\\
                  & $(\pm0.1500,\ \pm0.1500,\ -0.1501)$ & $4$ & $+1$\\
                  & $(\pm0.0012,\ 0,\ 0.1453)$ & $2$ & $+1$\\ \hline
            $0.2$ & $(\pm0.0513,\ 0,\ 0.0016)$ & $2$ & $+1$\\
                  & $(0,\ \pm0.0520,\ 0.0016)$ & $2$ & $+1$\\
                  & $(\pm0.1318,\ \pm0.1318,\ 0.1318)$ & $4$ & $-1$\\
                  & $(\pm0.0072,\ 0,\ 0.2580)$ & $2$ & $+1$\\
        \end{tabular}
        \end{ruledtabular}
    \end{minipage}\hfill
    \begin{minipage}[t]{0.49\linewidth}
        \centering
        \caption{Coordinates of the Weyl points in the lattice model for $\bm{B}\parallel[111]$ (in units of $1/a$). One representative $\bm{k}$ is shown for each set of three; the others are obtained by cyclic permutations of $(k_{x},k_{y},k_{z})$.}
        \label{tab: S lattice weyl 111}
        \begin{ruledtabular}
        \begin{tabular}{cccc}
            $r/a$ & $(k_{x},k_{y},k_{z})$ & Number & Charge\\ \hline
            $0.1$ & $(-0.0012,\ -0.0010,\ 0.1090)$ & $3$ & $+1$\\
                  & $(0.0010,\ 0.1118,\ 0.0012)$ & $3$ & $+1$\\
                  & $(-0.1137,\ 0.1137,\ -0.1137)$ & $3$ & $+1$\\
                  & $(-0.1983,\ -0.1983,\ -0.1983)$ & $1$ & $+1$\\
                  & $(0.0036,\ -0.0016,\ -0.0016)$ & 3 & $-1$ \\ 
                  & $(-0.0036,\ 0.0016,\ 0.0016)$  & 3 & $+1$ \\ \hline
            $0.2$ & $(0.1003,\ 0.1003,\ -0.1004)$ & $3$ & $-1$\\
                  & $(-0.0040,\ -0.0004,\ 0.1932)$ & $3$ & $+1$\\
                  & $(0.0043,\ 0.0004,\ 0.1991)$ & $3$ & $+1$\\
                  & $(0.1727,\ 0.1727,\ 0.1727)$ & $1$ & $-1$\\
                  & $(0.0040,\ -0.0018,\ -0.0018)$ & 3 & $-1$ \\ 
                  & $(-0.0040,\ 0.0018,\ 0.0018)$  & 3 & $+1$ \\ 
        \end{tabular}
        \end{ruledtabular}
    \end{minipage}
\end{table}

% ============================================================
\bibliography{Reference}